%% file: main.tex
\documentclass[10pt,a4paper,twocolumn]{article}
\usepackage{style}
\graphicspath{{figures/}}
\renewcommand{\dedication}{%
To the memory of two colleagues of my years at LAAS-CNRS:\\
Jean-Paul Laumond, whose theoretical work on nonholonomic motion planning and control inspired my early studies,\\
and Simon Lacroix, who gave so much to field and aerial robotics, and who welcomed me at LAAS and treated me like a son.\\
They loved science, they escaped fame, and they left us too early.}
\begin{document}
\maketitleblock
{Is Control a Solved Problem\\ in Aerial Robotics?}
{A history of design and control, from the quadrotor of 1907\\ to the golden decade of multirotors, today and beyond}
{Antonio Franchi\textsuperscript{1,2}}
{\textsuperscript{1}Department of Computer, Control and Management Engineering, Sapienza University of Rome, 00185 Rome, Italy\\ \textsuperscript{2}Robotics and Mechatronics, Faculty of Electrical Engineering, Mathematics \& Computer Science,\\ University of Twente, 7522NB Enschede, The Netherlands}
{The quadrotor is often introduced as a child of the twenty-first century. It is older than the helicopter that we all know: it lifted a person in 1907, it was abandoned, and it came back almost a century later as a toy and then as the most common robot in aerial robotics research. This work tells that history by following two threads that are usually separated, the design of the machine and its control. The guide is a small lateral force that appears when a flying machine produces a moment. In helicopters and tail-sitters this force creates zero dynamics that are not asymptotically stable. It was neglected in the approximate models of the 1990s, it is zero by design in the quadrotor, and it was brought back on purpose, as an independent input, in the fully actuated multirotors of the last decade. Along the way I reconstruct how the first robotic quadrotors were built between 2002 and 2011, using the publications of the time and the direct testimony of three of the people who built them, and I revisit the episode of the accelerometer, a sensor that worked for years for a reason that most of its users had not understood. The story arrives at an open question of today, what the redundancy of the most recent machines is really for. The question in the title receives an answer only at the end, and it depends on the machine, on the task and on the assumptions.}
{aerial robotics, multirotor design, nonlinear control, history of robotics, differential flatness, zero dynamics}

\section{Introduction}
\label{sec:intro}

\lettrine{I}{s control} a solved problem in aerial robotics? The question is difficult, and to answer it I went back in time to see where it came from. I wanted to know who had made the first small flying robots, with which parts, with which equations, and what they had believed about them. What I found was more interesting than the answer, and it is the subject of this work.

The question speaks of control, but the history has two protagonists, and the other one is design. In a flying machine the two cannot be separated. The design decides which forces and moments the machine can produce, and therefore which control problem has to be solved. Some of the best ideas in this history are control problems that a good design made disappear, and some of the hardest control problems were created by a design that was excellent for another purpose.

\begin{figure*}[t]
\centering
\input{timeline}
\caption{The two threads of this history. Above the line, the events that belong mainly to design. Below, the ones that belong mainly to modeling and control. The time axis is not to scale.}
\label{fig:timeline}
\end{figure*}
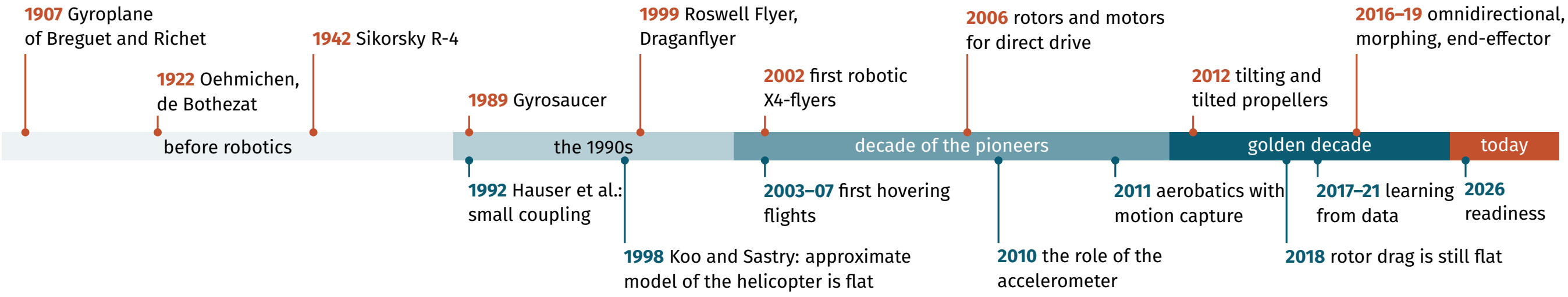

Several surveys classify the controllers that have been proposed for multirotors, and explain their models~\cite{mahony12,hua13,hamelsoueres,mahony16}. I do not try to repeat them. I follow instead one physical detail, a small lateral force that some machines produce together with the moment, because it connects episodes that are normally told apart: why helicopters are hard to position precisely, why the quadrotor was so attractive for roboticists, why the accelerometer worked for a reason different from the one that was given, and why the most recent platforms do not look like quadrotors anymore. The main events are placed in time in Fig.~\ref{fig:timeline}.

\paragraph{Sources and method.} The reconstruction uses three kinds of sources. The first is the technical literature of each period, read as a historical document, with attention also to what the authors wrote about their hardware. The second is the literature on the history of rotorcraft, mainly the account of Leishman~\cite{leishman}. The third is direct testimony. In June 2022 I asked three pioneers of robotic quadrotors how the early years had really been: Pauline Pounds, who built the X-4 Flyer at the Australian National University, and Pedro Castillo-Garcia, of Heudiasyc in Compi\`egne, answered in writing, and Tarek Hamel, of I3S in Sophia Antipolis, answered in a telephone conversation of which I took notes. They knew that their answers would be made public. I cite these sources as personal communications~\pc{P}, \pc{C}, \pc{H}. They are recollections, collected fifteen or twenty years after the facts, and wherever possible I compare them with what was published at the time. For the last part of the story I can add a fourth source, because from 2010 on I was there.

\section{Before robotics: the quadrotor that lost}
\label{sec:before}

\subsection{Two different wishes}

\begin{figure*}[t]
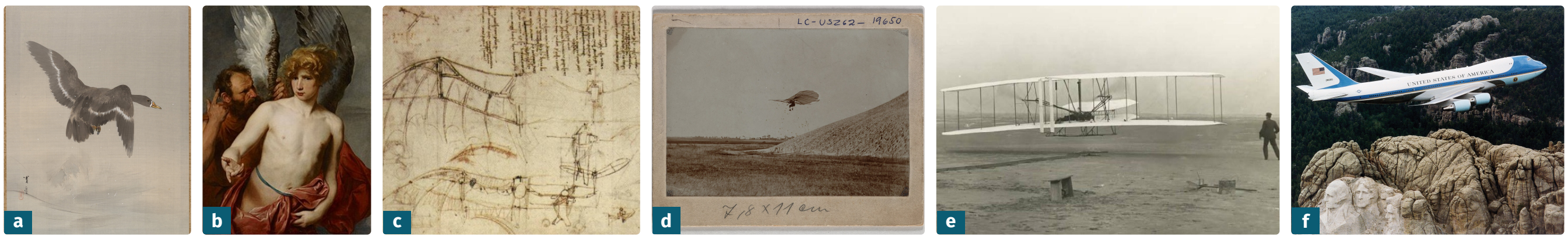

\centering
\panel{.120}{2.6cm}{flying-goose}{a}\hfill
\panel{.108}{2.6cm}{daedalus}{b}\hfill
\panel{.165}{2.6cm}{leonardo}{c}\hfill
\panel{.175}{2.6cm}{lilienthal}{d}\hfill
\panel{.220}{2.6cm}{wright}{e}\hfill
\panel{.175}{2.6cm}{airliner}{f}
\caption{The wish to go far. (a)~A flying goose, by Watanabe Seitei, 1887. (b)~Daedalus and Icarus in the painting of Anthony van Dyck, 1615--1625. (c)~Leonardo da Vinci, sketch of a flying machine, c.~1488. (d)~Otto Lilienthal with one of his gliders, 1895. (e)~The first flight of the Wright brothers, 17 December 1903. (f)~Modern aviation. Credits for all the pictures are listed at the end of this work.}
\label{fig:wings}
\end{figure*}

Birds cross oceans, and people have always envied them. The myth gave wings to Daedalus and Icarus, Leonardo drew flapping machines around 1488, Otto Lilienthal glided from his hills in the 1890s, and in 1903 the Wright brothers flew with an engine (Fig.~\ref{fig:wings}). From there modern aviation begins. That line of history answers one wish, which is to cover long distances in a short time.

There is a second wish, and it has its own history: to take off and land anywhere, and to stay still in the air. A conventional airplane cannot do it, because its wings need to move through the air. A machine that does not move must push the air down by itself, and so it needs rotors. The two wishes lead to different machines and, as we shall see, to different ideas of what it means to control them well. For the first, a good controller is one that travels efficiently and safely. For the second, it is one that stays exactly where it has been asked to stay.

\subsection{Four rotors in 1907}

\begin{figure*}[t]
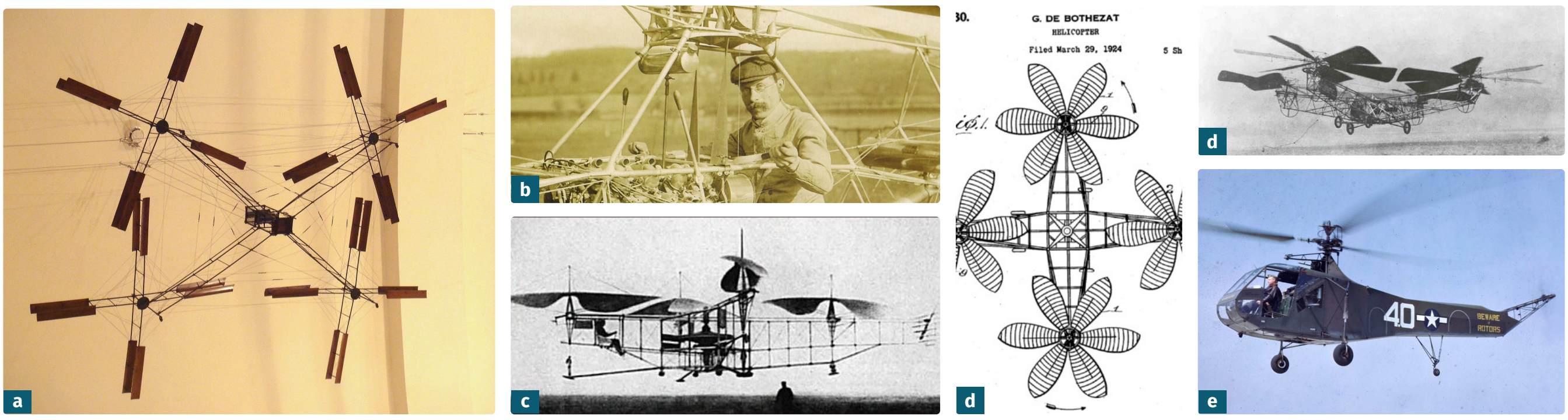

\centering
\panel{.315}{4.6cm}{breguet}{a}\hfill
\begin{minipage}[b]{.275\linewidth}\panel{1}{2.24cm}{cornu}{b}\\[1.2mm]\panel{1}{2.24cm}{oehmichen}{c}\end{minipage}\hfill
\panel{.145}{4.6cm}{bothezat-patent}{d}\hfill
\begin{minipage}[b]{.235\linewidth}\panel{1}{1.7cm}{bothezat-photo}{d}\\[1.2mm]\panel{1}{2.78cm}{sikorsky-r4}{e}\end{minipage}
\caption{The wish to stay. (a)~A museum model of the Gyroplane No.\,1 of Breguet and Richet, 1907. (b)~Paul Cornu in his helicopter, 1907. (c)~\'Etienne Oehmichen's No.\,2, 1922--1924. (d)~The quadrotor of George de Bothezat, in the drawing of US patent 1,749,471, filed in 1924, and in a photograph of 1923. (e)~The Sikorsky R-4, the design that won.}
\label{fig:early}
\end{figure*}

How many rotors? The first answers are surprising for anybody who believes that the quadrotor is a recent invention. In the late summer of 1907, less than four years after the first flight of the Wright brothers, the Gyroplane No.\,1 of Louis and Jacques Breguet and Charles Richet lifted a person off the ground at Douai (Fig.~\ref{fig:early}a). The pilot, a Mr.~Volumard, was apparently chosen also because he was light. The machine had an engine in the middle and four long arms, and at the end of each arm there was a biplane rotor with four blades on each level, for a total of 32 lifting surfaces. One diagonal pair of rotors turned clockwise and the other counterclockwise~\cite{aviastar}. It was, in every sense, a quadrotor.

It rose to about $0.6\,\mathrm{m}$, and to about $1.5\,\mathrm{m}$ in later tests.\footnote{The sources disagree on the date of the first lift: 24 August, 19 September and 29 September 1907 are all reported~\cite{aviastar}.} It was not a free flight, because assistants on the ground kept the machine steady. It carried its pilot off the ground, but it lacked stability and a proper means of control~\cite{leishman}. In the same autumn Paul Cornu tried with two rotors, one at each end of the machine (Fig.~\ref{fig:early}b), and reported flights of a few seconds at low altitude.

Fifteen years later quadrotors were flying freely, on both sides of the Atlantic. In France, \'Etienne Oehmichen, an engineer at Peugeot, built his No.\,2 (Fig.~\ref{fig:early}c). Four large two-bladed rotors gave the lift. Five smaller rotors with reversible pitch gave lateral control, two propellers pushed the machine forward, and one more, at the front, steered it. On 4 May 1924 it closed a circuit of about one kilometer in 7 minutes and 40 seconds, for most of the time at about one meter from the ground~\cite{thisday}, and Leishman reports that the machine was judged ``perfectly maneuverable and stable''~\cite{leishman}. In the United States, George de Bothezat, who had written one of the first technical works on the aerodynamics of rotating wings, built with Ivan Jerome one of the largest helicopters of the time, with four rotors of six wide blades each at the ends of a cross (Fig.~\ref{fig:early}d). It was controlled by changing the pitch of the blades, together, differentially and cyclically, and it was flown without any help from the ground. In its first flight, on 18 December 1922, it hovered for one minute and 42 seconds while it drifted with the wind, and more than one hundred flights followed, always low and slow, some of them with passengers~\cite{glines}. The project was canceled because its performance was insufficient and because the interest of the army was moving to the autogiro~\cite{leishman}.

So a quadrotor could hover one century ago. It did so because a pilot was closing the loop, and the pilot had a hard life. To balance the machine of de Bothezat, recalled the test pilot Harold Harris, ``was really a tightrope walk in four directions''~\cite{glines}. The thrust was there and the actuation was there. What was missing was somebody, or something, that could do that work without getting tired.

\subsection{Why the helicopter won}
\label{sec:won}

So the quadrotor was there, it lifted people, it could even hover, and it lost. The configuration that prevailed was a machine with one large rotor and a small one on the tail. Igor Sikorsky's R-4 (Fig.~\ref{fig:early}e) was the first helicopter to be produced in large numbers, and most helicopters still look like it. Other configurations appeared again after the war, and in the 1950s and 1960s the American government financed machines with four tilting propellers or ducted fans, such as the Curtiss-Wright X-19 and the Bell X-22~\cite{pounds04}. None of them changed the general picture. For decades the helicopter has been the best trade-off among maneuverability, mechanical simplicity and efficiency.

Read as designs, these machines are different answers to the same question: how do you lift a weight, cancel the reaction torque of the rotors, and still have something left to steer? The quadrotors canceled the torque by symmetry, with rotors turning in opposite directions. The price was four rotors, four transmissions, and a pilot who had to coordinate all of it. Sikorsky put all the lift in one rotor, all the complication in its hub, and used a small propeller on the tail to cancel the torque.

It would be tempting to conclude that the quadrotor lost only because it lacked a fast and tireless pilot, which arrived eighty years later in the form of a small computer. This is one possible reading, and it should be taken as such. The engines were heavy, the transmissions were unreliable, and a better controller alone might not have saved those machines. What we can say with more confidence, and with numbers, is that at that size the simplest way of controlling a quadrotor, which is to change the speed of its rotors, was not available. I come back to this in Section~\ref{sec:scale}.

\section{From the helicopter to the quadrotor: one small force}
\label{sec:force}

\subsection{Roboticists look up}

In the 1990s the control of mobile robots on the ground had become a mature subject, and the book edited by Jean-Paul Laumond in 1998 is a good picture of that maturity~\cite{laumond}. When a problem in the plane is under control, a roboticist looks up and wants the third dimension.

\begin{figure}[t]
\centering
\input{families}
\caption{Looking up. The three families of machines that met at the first aerial robotics competitions, in schematic drawings. They illustrate the principle of each family and do not reproduce the robots that competed. (a)~Tail-sitter: the propeller is at the top and the flaps that steer it are at the bottom. (b)~Blimp. (c)~Helicopter.}
\label{fig:iarc}
\end{figure}
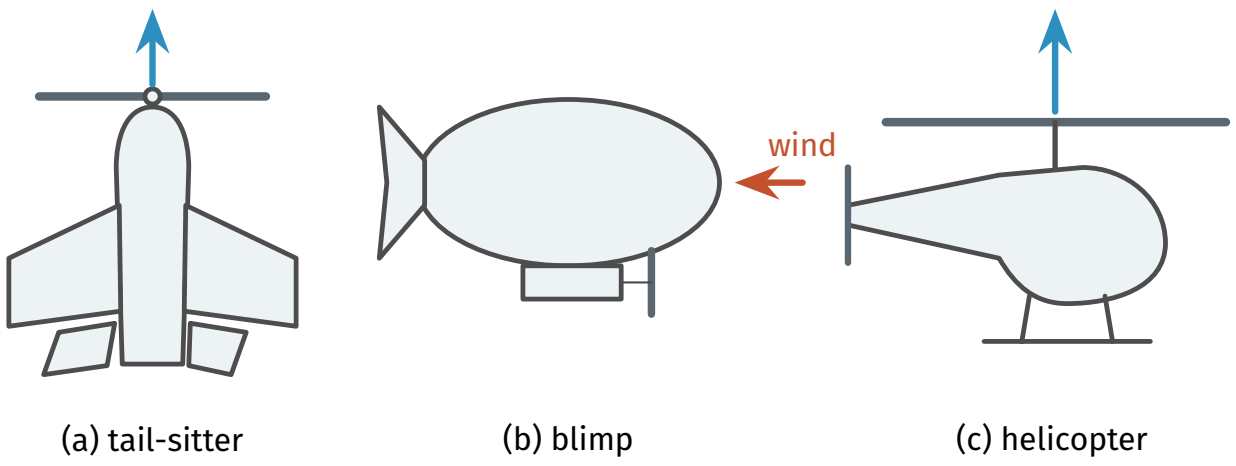

Some had already started. In 1991 the first International Aerial Robotics Competition asked for something that many considered almost impossible: a completely autonomous flying robot that moves a metallic disc from one side of an arena to the other. It is worth noticing that the first task given to aerial robots was a task of manipulation. The machines that competed in those years were a small zoo (Fig.~\ref{fig:iarc}). There was a tail-sitter from the University of Texas, a blimp from the Technical University of Berlin and, in 1995, the helicopter from Stanford that won the competition~\cite{stanford}.

These machines were beautiful, and they were not what a robotics laboratory needed. They were dangerous, noisy and polluting, expensive to build and to maintain, and unsuitable for indoor flight. Hamel, who before 1998 worked with Rogelio Lozano on a model helicopter, remembers a platform that was frightening and impractical, on which experiments were nearly impossible~\pc{H}. Above all, these machines came from a world in which one flies to cover distances, while a roboticist wants the robot to be \emph{there}, in that point, and to stay there. If I cannot place my end-effector precisely, what can I do with this system as a roboticist?

For the blimp the difficulty is evident, because the wind takes it away. This did not discourage everybody. At LAAS-CNRS Simon Lacroix and his colleagues chose a blimp exactly because it can fly low, safely and for a long time. Their Karma flew for the first time in November 2001. They modeled its dynamics, designed its control, and from its images they built maps of the terrain while they estimated where the vehicle was, with an accuracy of centimeters~\cite{karma}. They knew the limit of their machine very well, and wrote that the wind was its ``main and sole enemy.'' For the helicopter and the tail-sitter the difficulty is more subtle, and it is the technical heart of this history.

\subsection{The force that nobody asked for}

A helicopter is underactuated. To move sideways it must first incline itself, so that its thrust points a little to the side. This is often presented as the difficulty, and it is not necessarily a problem. The problem is \emph{how} it inclines itself.

In a helicopter the swashplate changes slightly the direction of the thrust. The rotor is above the center of mass, so the inclined thrust produces the desired moment. But it also produces a lateral force that was not requested, in the same direction in which we want to go. A tail-sitter has its flaps at the bottom, below the center of mass. To rotate the nose forward it must push its bottom backward, so the unwanted force goes in the opposite direction (Fig.~\ref{fig:coupling}). If you ask a tail-sitter to go forward, first it goes backward, and only then forward. Hamel suggests the comparison with a boat that has one propeller and one rudder: there too, the moment is obtained by changing the direction of a force, and the force does not come alone~\pc{H}.

\begin{figure*}[t]
\centering
\input{coupling}
\caption{How three machines produce the same pitch moment (green). The helicopter and the tail-sitter incline their thrust (blue, exaggerated) and obtain also a lateral force (red) that was not requested. The quadrotor changes only the intensities of its thrusts, not their directions. The hollow circle is the center of oscillation, discussed in Section~\ref{sec:zd}.}
\label{fig:coupling}
\end{figure*}

With the vertical axis pointing up, a simple model that contains the three machines is
\begin{align}
m\ddot{\p} &= -mg\,\e + u_f\R\e + \R\bm{\Sigma}\um, \label{eq:p}\\
\J\dot{\w} &= -\w\times\J\w+\um, \label{eq:w}
\end{align}
where $\p$ is the position of the center of mass, $\R$ the attitude, $\w$ the angular velocity in the body frame, $m$ and $\J$ the mass and the inertia, $u_f$ the total thrust and $\um$ the moment. The matrix $\bm{\Sigma}$ describes the small force that comes together with the moment. In the literature these terms are known as small body forces.

\subsection{What the small force does: the zero dynamics}
\label{sec:zd}

It is a small force. Why should we care? Consider the motion in a vertical plane near hovering. Let $x$ be the horizontal position of the center of mass, $\theta$ the inclination, positive when it accelerates the robot toward positive $x$, $\tau$ the moment, $J$ the inertia, and $h$ the distance between the center of mass and the point where the thrust is inclined. For small angles
\begin{equation}
m\ddot x = mg\,\theta \pm \frac{\tau}{h},\qquad J\ddot\theta=\tau,
\label{eq:planar}
\end{equation}
with the plus for the helicopter and the minus for the tail-sitter. Now ask for perfection, that is, for a center of mass that does not move at all. Setting $\ddot x=0$ leaves no freedom to the moment, $\tau=\mp mgh\,\theta$, and what remains is
\begin{equation}
\ddot\theta = \mp\frac{mgh}{J}\,\theta .
\label{eq:zd}
\end{equation}
These are the \emph{zero dynamics} of the system, the motion that remains inside when the output is kept identically at zero~\cite{isidori}. For the helicopter,~\eqref{eq:zd} is a pendulum hanging down: the two poles are imaginary, and the body swings forever. For the tail-sitter it is a pendulum standing up: one pole is real and positive, and the body falls. In both cases the perfect position is paid with an attitude that is not asymptotically stable.

This does not mean that these machines cannot be controlled. They can be stabilized, and they fly. It means that if one insists on a perfect tracking of the center of mass, some other part of the state oscillates or diverges. And what decides between the pendulum that swings and the one that falls is only where the designer has put the actuator, above or below the center of mass. It is a line on a drawing, and feedback cannot move it: the zero dynamics are invariant under state feedback~\cite{isidori}.

\paragraph{A better point to look at.} The zero dynamics depend on the output, so one may ask whether the center of mass is the right point. In the plane there is a better one. Martin, Devasia and Paden~\cite{martin96} showed that a rigid body with this kind of actuation is differentially flat, and that a flat output is the position of the Huygens center of oscillation. For the model~\eqref{eq:planar} this is the point of the body axis at the distance
\begin{equation}
\ell=\frac{J}{mh}
\label{eq:ell}
\end{equation}
from the center of mass, on the opposite side with respect to the point where the thrust is inclined (hollow circles in Fig.~\ref{fig:coupling}). Its horizontal position is $z=x\mp\ell\,\theta$, and~\eqref{eq:planar} gives simply $\ddot z=g\,\theta$. The small force has disappeared from the equation, and this point moves exactly as the center of mass of a machine that does not have it.\footnote{\label{fn:flat}In three dimensions the result does not extend directly. For a body with inertia $\mathrm{diag}(J_1,J_1,J_3)$, the acceleration of the same point is aligned with the thrust axis, up to gravity, only when the spin $\omega_3$ around that axis is zero. Otherwise a lateral term $\mp\frac{J_3}{mh}\,\omega_3\,[\omega_1\ \omega_2]^\top$ remains. I am not aware of a flat output of the complete three-dimensional model with nonzero small body forces and freely assigned heading.}

Has the problem disappeared as well? I do not think so. The force is still there, and it still moves the center of mass and every other point of the body, including the one where we would put a tool. From the definition of $z$ one obtains
\begin{equation}
x = z\pm\frac{\ell}{g}\,\ddot z ,
\label{eq:xz}
\end{equation}
so whoever wants to choose the motion of the center of mass must solve~\eqref{eq:xz} for $z$, and its free solutions are exactly those of~\eqref{eq:zd}. The pendulum was not removed. It was moved from the controller to the planner. If instead one accepts to control $z$ and to let $x$ go where it goes, the difference is small and not negligible. With $\ell=0.2\,\mathrm{m}$ and an acceleration of $3\,\mathrm{m/s^2}$ it is about $6\,\mathrm{cm}$. Finally, the better point is not marked on the machine. To find it one must know $m$, $J$ and $h$, which change with every payload, and I come back to the price of not knowing them well in Section~\ref{sec:exact}.

\subsection{The approximation of the 1990s}

The control community knew this problem from another machine. In 1992 John Hauser, Shankar Sastry and George Meyer studied an aircraft inspired by the Harrier, which can hover on four jets and turns in roll with small jets at the tips of its wings~\cite{hauser}. Those small jets are not vertical, so when the aircraft rolls to one side it is also pushed slightly to the other. The system is ``slightly'' non-minimum phase, and exact input-output linearization gives a controller that is perfect on the output and unacceptable inside. Their proposal was to ignore the small coupling when the controller is designed, and then to prove that the true system still behaves well. They noted that neglecting the coupling was already common practice in flight control, and gave it a justification.

In 1998 John Koo and Shankar Sastry applied the same idea to the helicopter~\cite{koo}. First they showed that exact linearization, for several choices of the output, leaves unstable zero dynamics. Then they neglected the coupling between moments and lateral forces, $\bm{\Sigma}\um\approx\bm 0$. The approximate system can be completely linearized by dynamic feedback, it is differentially flat with position and heading as outputs, and the controller designed on it keeps the tracking error of the true model bounded.

Differentially flat means, in simple words, that if you tell me where the robot must be and where it must look, at every instant, then I can tell you everything else without integrating any differential equation: the attitude, the velocities, the thrust and the moments~\cite{fliess}. For planning and for control it is a gift.

But it was an approximation. In a helicopter $\bm{\Sigma}\um$ is small and it is there. The simpler model can be used to control the machine, and the tracking will be good and not perfect. For somebody who wants to travel this is fine. For somebody who wants to grasp an object it may not be.

\subsection{The toy that made it exact}
\label{sec:toy}

\begin{figure}[t]
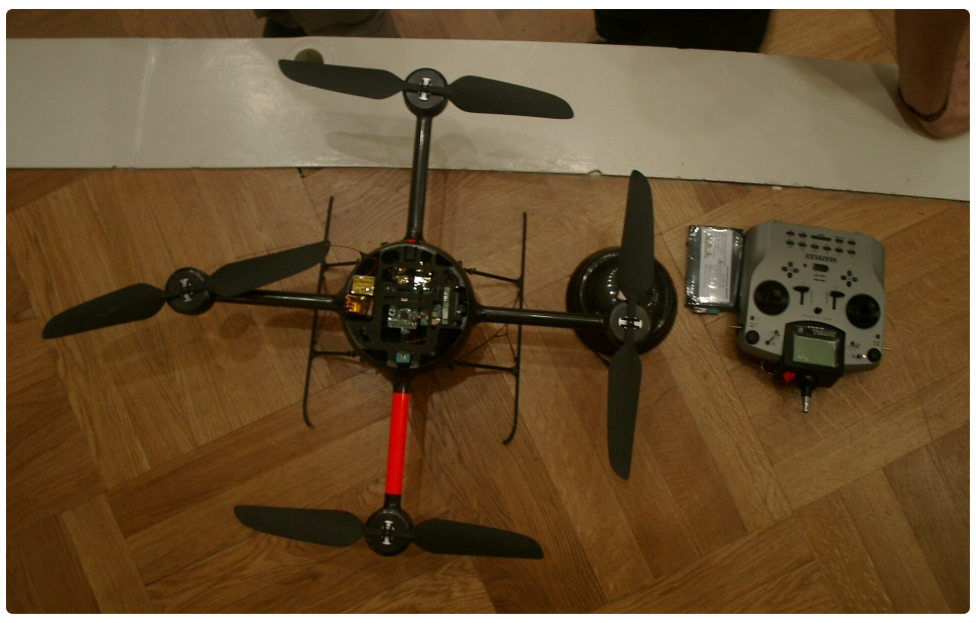

\centering
\panel{.75}{4cm}{toy-quadrotor}{}
\caption{A small electric quadrotor with its radio transmitter, photographed in Berlin in December 2006.}
\label{fig:toys}
\end{figure}

In the meantime, in the shops, there was a toy. In 1989 the Japanese company Keyence sold the Gyrosaucer~\cite{keyence}, a small radio-controlled object of white foam with four propellers. In 1999, after five years of development, came the Roswell Flyer of Area Fifty-One Technologies, advertised as an ``alien anti-gravity device''~\cite{roswell}, and in the same year the Draganflyer~\cite{draganfly}. The quadrotor was back, less than one meter wide, and electric (Fig.~\ref{fig:toys}). At Stanford, in the same years, Ilan Kroo and Fritz Prinz went even further in the same direction, with the Mesicopter, a project that aimed at rotorcraft of a few centimeters~\cite{kroo}.

For a roboticist it had everything: small, electric, cheap, reasonably safe indoors. But for me the most beautiful reason is in equation~\eqref{eq:p}. To produce a moment, the quadrotor does not incline any thrust. It increases one and decreases the opposite one. The directions do not change, only the intensities (Fig.~\ref{fig:coupling}c), and therefore
\begin{equation}
\bm{\Sigma}=\bm 0 .
\end{equation}
This is not an approximation. It is zero by structure, that is, by design. What Koo and Sastry had to neglect in the helicopter does not exist in the quadrotor. No internal dynamics remain, and position and heading are flat outputs of the model as it is. The model that was approximate for the machine that had won was exact for the machine that had lost. The theory was already there in 1998, inside a work on helicopters, before the roboticists had their quadrotor.

\subsection{What an exact zero is worth}
\label{sec:exact}

One could object that the small force can be compensated. If the center of oscillation is known, the helicopter in the plane is as flat as the quadrotor. The difference appears when it is not known exactly, and it never is.

Suppose that the controller uses an estimate $\hat\ell$ of the distance~\eqref{eq:ell}, and so regulates the point $\hat z=x\mp\hat\ell\,\theta$. Then
\begin{equation}
\ddot{\hat z}=g\,\theta+\delta\,\ddot\theta,\qquad \delta=\pm(\ell-\hat\ell),
\label{eq:delta}
\end{equation}
and the zero dynamics are back, $\ddot\theta=-(g/\delta)\,\theta$, however small the error is. For $\delta>0$ they oscillate, for $\delta<0$ they diverge, and the smaller the error, the faster they are. No controller that relies on an exact inversion survives this for $\delta<0$.

A less ambitious controller does survive, within a limit that can be computed. Take a linear feedback of $\hat z$, $\dot{\hat z}$, $\theta$ and $\dot\theta$ that, without error, would place the four poles of the system in $-\lambda$. With the error, the Routh--Hurwitz criterion says that the loop is stable if and only if
\begin{equation}
\frac{\lambda^2\,\delta}{g}>-\frac{4}{5}.
\label{eq:margin}
\end{equation}
On the unfavorable side the error must remain below $0.8\,g/\lambda^2$, which is about $8\,\mathrm{cm}$ for $\lambda=10\,\mathrm{rad/s}$ and only $2\,\mathrm{cm}$ for $\lambda=20\,\mathrm{rad/s}$. The more agile the robot must be, the better one must know this point. The same formula says what happens if the small force is simply ignored, with $\hat\ell=0$. A tail-sitter with $\ell=0.2\,\mathrm{m}$ cannot go beyond $\lambda\approx6.3\,\mathrm{rad/s}$. A helicopter is on the favorable side and remains stable, although less and less damped as $\lambda$ increases. This might be one of the reasons why the approximation of the 1990s worked so well.

In the quadrotor $\ell=0$, and there is nothing to estimate and nothing to compensate. The mass, the inertia and the position of the actuators do not enter in the choice of the point. One error remains possible, on the position of the center of mass itself, and it has the same effect as $\delta$ in~\eqref{eq:delta}. But it is the only one, and it can use the whole margin of~\eqref{eq:margin}. In the other machines the same margin must be shared with the errors on $m$, $J$ and $h$. For this reason I would expect a machine that does not have the force to tolerate a poorer knowledge of its center of mass than a machine that has the force and compensates it. This is a conjecture and not a theorem. An error on the center of mass changes also $h$ and $\ell$, and for some shapes of the body these effects could partly cancel. A comparison in three dimensions, for a whole class of controllers, would have to be proven, and it would be a nice result to have. What can be said already now is simpler: a force that does not exist needs no model.

\subsection{Why small is different}
\label{sec:scale}

There is a second reason for which the quadrotor came back as a small machine. A quadrotor of today has no swashplate and no variable pitch. It has four motors and four rigid propellers, and it is controlled by accelerating and braking them. This is possible only if the propellers are light enough, and lightness, here, depends on size in a dramatic way. For geometrically similar rotors made of the same material the mass grows with the cube of the radius, and the moment of inertia $J_r$ with its fifth power.

Table~\ref{tab:rotor} gives some numbers. The first two rows are robots of the pioneers' decade, computed with published parameters. The third asks what would happen if the rotor of the X-4 Flyer were enlarged to the size of Oehmichen's, $7.5\,\mathrm{m}$ of diameter, and turned at his speed of 145 revolutions per minute. A useful measure of the agility of a rotor is the time $T_r=J_r\Omega/Q$, where $\Omega$ is the speed at hover and $Q$ the aerodynamic torque that resists the rotation. The last column gives the extra torque, relative to $Q$, that is needed to increase the speed by $10\,\%$, and so the thrust by about $20\,\%$, in $50\,\mathrm{ms}$. In the robots it is of the same order as the torque that the motor is already giving. At the size of 1922 it would be about one hundred times larger.

\begin{table}[t]
\centering
\caption{Rotor inertia and agility at two scales.}
\label{tab:rotor}
\small\sffamily
\setlength{\tabcolsep}{3.6pt}
\begin{tabular}{@{}lcccc@{}}
\toprule
 & $J_r$ & $\Omega$ & $T_r$ & torque\\[-1pt]
 & [$\mathrm{kg\,m^2}$] & [rad/s] & [s] & ratio\\
\midrule
Draganflyer-class~\cite{tayebi04} & $3.4\cdot10^{-5}$ & 621 & 0.5 & 0.9\\
X-4 Flyer~\cite{poundsthesis} & $8.2\cdot10^{-5}$ & 906 & 0.9 & 1.7\\
X-4 rotor scaled to 1922 & $5.0\cdot10^{2}$ & 15.2 & 52 & 104\\
\bottomrule
\end{tabular}\\[3pt]
\parbox{\linewidth}{\footnotesize\sffamily\color{muted} First row: $m=0.468\,\mathrm{kg}$ and the thrust and drag coefficients given in the reference. Second row: two blades of $4.09\cdot10^{-5}\,\mathrm{kg\,m^2}$, $m=4.34\,\mathrm{kg}$, radius $0.165\,\mathrm{m}$. Third row: scaling law only, with $J_r\propto R^5$ and the same aerodynamic coefficients. It is not a measurement of the real machine.}
\end{table}

The third row is an order of magnitude and nothing more, because the real blades were certainly lighter than a scaled copy. But even if they had been five times lighter, the ratio would still be about twenty. A large quadrotor therefore needs a mechanism that changes the pitch of the blades at constant speed, one for each rotor, and this is the mechanics that burdened the machines of the 1920s. A small one does not. Hamel adds the electrical side of the same argument: once batteries could deliver high currents, it became convenient to change the speed of the motors instead of moving the blades with servomotors~\pc{H}. The complication did not vanish. The small scale allowed the designers to move it from the mechanics, where it is heavy and breaks, to the computation, where it weighs almost nothing.

\section{The decade of the pioneers, 2002--2011}
\label{sec:pioneers}

In 2002 the model was known and the toy was in the shops, but the toy was guided by a person with a remote control, and roboticists wanted it autonomous. A torque-controlled second-order system seemed trivial to stabilize. It took about five years to make it hover reliably, and about ten to master it. In this section I look at what happened in those years on the workbench, on the blackboard, and between the two.

\subsection{On the workbench}

Several groups started in the same years: Pounds, Robert Mahony and their colleagues in Australia~\cite{pounds02,pounds04}, Castillo, Dzul and Lozano in Compi\`egne~\cite{castillo}, Altu\u{g}, Ostrowski and Mahony at the University of Pennsylvania~\cite{altug}, Bouabdallah, Murrieri and Siegwart in Lausanne~\cite{bouabdallah04}, Hoffmann, Tomlin and their colleagues at Stanford~\cite{starmac}, Guenard, Hamel and Moreau at CEA and I3S in France~\cite{guenard}. Not even the name was settled. For years the literature speaks of X4-flyers, four-rotor helicopters, quad-rotors and quadrocopters, and the word ``quadrotor'' became standard only slowly~\pc{P}.

\paragraph{Thrust.} The first obstacle was not control. It was to leave the ground with something useful on board. A quadrotor spends most of its life hovering, so its rotors must be designed for static thrust, and such rotors did not exist at that scale. The groups began with propellers of model airplanes, designed for forward flight, and the vehicles were very inefficient~\pc{P}. The first Australian X4-flyer, in 2002, shows the consequences~\cite{pounds02}. Its motors came from radio-controlled racing cars. The vehicle weighed just less than $2\,\mathrm{kg}$ without batteries, and its maximum thrust was about $2.9\,\mathrm{kg}$. The current arrived through a cable from the battery of a truck, and the losses in the cable consumed a good part of the remaining margin. One figure of that work shows the vehicle over a metallic grid. The caption says, with rare honesty, that the X4-flyer is `almost' in flight.

The answer of the group was to design the rotors. This too required two attempts, because the first design had not taken properly into account the Reynolds number, which at this scale is low and changes the behavior of the airfoil~\pc{P}. The second used thin blades of carbon fiber that twist under load, and the twist had to be predicted by a simulator that put together the aerodynamics and the elasticity of the blade, so that the tips would reach the right angle exactly at the operating speed~\cite{pounds04,pounds06}. The rotors had a diameter of $330\,\mathrm{mm}$, for a vehicle of $4\,\mathrm{kg}$ and about one meter that was meant to carry $1\,\mathrm{kg}$. For that body they were tiny, and their tips had to move at about $0.4$ times the speed of sound. Pounds measured the speed with an optical tachometer held one centimeter from the tip, and remembers a machine that ``buzzed angrily''~\pc{P}. Rotors made for quadrotors became easy to buy only around 2014.

\paragraph{Actuation.} The attitude of a quadrotor is controlled by changing quickly the speed of its rotors, so the bandwidth of the actuator is a limit for everything else. Brushless motors were still bulky and gave little torque, and many platforms used brushed motors with a gearbox. The French group closed the loop on the speed of brushed motors with optical encoders~\pc{H}. Pounds believes that the X-4 of 2006, with its brushless motors that move the rotors without any gear~\cite{pounds06}, was the first quadrotor of this kind~\pc{P}. The less visible problem was in the electronics. The commercial speed controllers limited the rate at which the command could change, to avoid peaks of current. For an airplane this is a reasonable protection. For a quadrotor it is a saturation placed in the worst possible point of the loop. The Australian group had to build its own boards with the research organization CSIRO, and since the limit could be reduced but not removed, it designed the attitude controller around it. The best responsiveness within the limits was given by a plain proportional controller. When it was presented at a control conference, the audience, as Pounds recalls, was not amused~\pc{P}.

I find this episode instructive. A simple controller was the result of a careful analysis of the hardware, and it could easily be mistaken for a lack of theory.

\paragraph{Energy and sensing.} Lithium-polymer batteries were new. The first ones used in Australia arrived as loose cells on trays, were assembled by hand, and from time to time caught fire, once during an open day of the university~\pc{P}. Inertial units were a cube of about ten centimeters in 1998, with information of poor quality~\pc{H}. The one that flew on the first X4-flyer weighed almost half a kilogram, on a vehicle of two. Small inertial units and small GPS receivers either did not exist or cost too much~\pc{C}, and the GPS receiver available to the French group gave one measurement per second, with a delay of about a second and a half~\pc{H}. This helps to explain something that looks strange today. Vision appears very early in this history, in the ground camera of Altu\u{g} and colleagues~\cite{altug} and in the visual servoing of Hamel and Mahony~\cite{hamelvs}, although it is much harder to use than GPS or motion capture. It was not a fashion. It was one of the few things that one could have.

\paragraph{Building without a net.} Circuit boards, wiring, airframes and rotors were made by hand, and the flight software was written from zero, because there was nothing to copy. In this situation a crash was not an event in the life of an experiment. It could be the end of it. Pounds describes long tests on the bench and on a tether before the first free flight, and one crash caused by too much confidence in the early code, when the vehicle went suddenly to full speed, out of the control of the pilot~\pc{P}. This is a part of the history that publications hardly mention, and it explains the prudence of many of their experimental sections. It also explains the distance between a theory that by 2002 was ready and the flights that arrived years later.

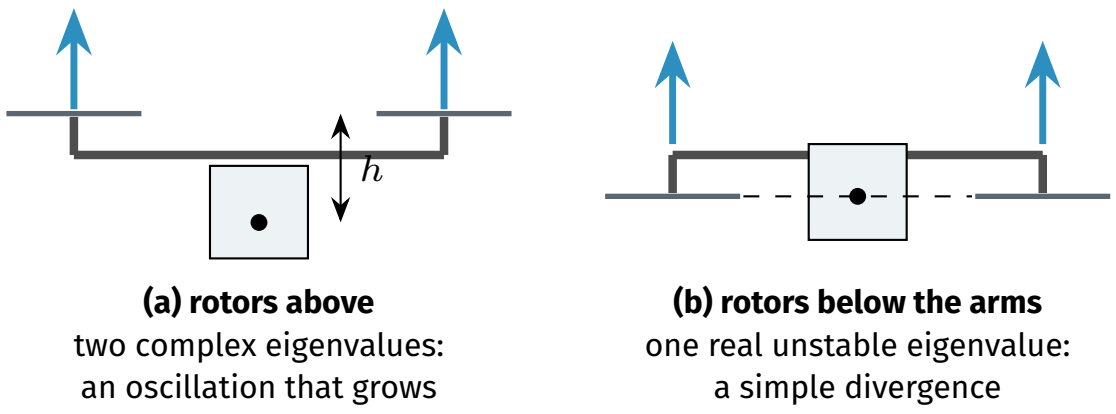
\begin{figure}[t]
\centering
\input{shape}
\caption{The shape of a quadrotor and its open-loop dynamics near hovering, drawn after the descriptions of Pounds~\cite{pounds06,poundsthesis} and Hamel~\pc{H}. (a)~Center of mass (dot) below the rotors. (b)~Rotors mounted below the arms, center of mass in their plane.}
\label{fig:shape}
\end{figure}

\paragraph{Shaping the dynamics by design.} The most interesting answer, for the argument of this work, concerns the shape of the vehicle. When a rotor moves through the air its blades flap, the thrust inclines slightly, and the vehicle receives a moment that depends on the height of the rotors with respect to the center of mass. Pounds and colleagues modeled this effect, added a sprung hub to adjust it, and placed the rotors \emph{below} the arms, because the analysis showed that this gave more favorable dynamics~\cite{pounds04} (Fig.~\ref{fig:shape}). In the final design the center of mass is practically in the plane of the rotors, and what is left is a purely divergent mode, which a controller corrects more easily than an oscillatory one~\cite{pounds06,poundsthesis}. The title of the work of 2004 says it all: ``Towards dynamically-favourable quad-rotor aerial robots''. Hamel describes the same alternative from the side of the theorist: with the center of mass at the height of the rotors or above them, one finds a zero and an unstable real eigenvalue, and with the center of mass below, a pair of complex ones~\pc{H}. To shape the dynamics with the drawing, before touching it with the feedback, is for me the highest form of control.

\subsection{On the blackboard}

While some people were assembling batteries, others were writing controllers, and sometimes they were the same people. In a few years almost every method known to the control community was applied to the quadrotor: exact linearization by dynamic feedback~\cite{mistler}, control Lyapunov functions with separate treatment of airframe and motors~\cite{hamel}, backstepping with visual feedback~\cite{altug}, nested saturations~\cite{castillo}, sliding mode~\cite{bouabdallah05}, quaternion-based attitude control~\cite{tayebi}, robust feedback linearization~\cite{mokhtari}, up to a unified treatment of vehicles propelled along one body axis~\cite{hua09} and to geometric control directly on $SE(3)$~\cite{lee}. For the control community, the nonlinear and fast dynamics were precisely the attraction~\pc{C}. The problem was new, the system was affordable, and it was an occasion to apply many methods~\pc{P}.

It is easy to smile at this abundance, and it would be unfair. Often there was no platform on which to try, so nobody could know which model was good. The models were conjectures, and they came from the closest relative, the helicopter, whose models had to be valid in fast forward flight, where the aerodynamics of the rotor is complicated. So the first models of the quadrotor carried many effects: gyroscopic torques of the rotors, dynamics of the motors, drag of various kinds. And without a common benchmark, as Hamel observes, no controller could be declared better than the others, which is one reason why new ones never stopped arriving~\pc{H}.

Then the robots started to fly, and it was found that much simpler models were enough near hovering, and later also in very agile maneuvers. The rigid body of~\eqref{eq:p} and~\eqref{eq:w} with $\bm{\Sigma}=\bm 0$ was doing most of the work. It was, essentially, the simplified model of 1998. More terms do not make a model better in general. They make it better for a question, and one must know which question is being asked.

\subsection{First hovering flights}

To say who hovered first one must say what one means by hovering. In 2003, in Compi\`egne, a Draganflyer was stabilized in real time with a controller that ran on a computer on the ground, connected to the radio of the toy, and with a magnetic tracker that measured position and orientation~\cite{castillo}. In Pennsylvania the first experiments with visual feedback had been restricted to the vertical and yaw motions~\cite{altug}. In Lausanne the OS4 was developed on a test bench that locked three degrees of freedom~\cite{bouabdallah04}, and in 2007 it reported autonomous take-off, hovering, landing and collision avoidance~\cite{bouabdallah07}. At Stanford, STARMAC reported autonomous hover in 2004, outdoors, with GPS~\cite{starmac}. Between 2005 and 2007 hovering became something that a robotics laboratory could do and repeat.

The progress can be followed in one number that every group reported, the accuracy with which the attitude was kept: first $\pm5^\circ$, then $\pm2^\circ$, then $\pm1^\circ$. The large Australian X-4, when it finally flew in 2007, stayed within half a degree with a controller running at only $50\,\mathrm{Hz}$~\pc{P}. For hovering, the small and cheap inertial units were what solved the problem in practice~\pc{C}. More than eighty years after de Bothezat, the tightrope walk could be left to a small computer.

\subsection{The sensor that was measuring something else}
\label{sec:acc}

Now the episode that I like the most, because everything worked and almost nobody knew why.

To keep a quadrotor horizontal one must know its inclination. The gyroscopes give the angular velocity, and its integral slowly drifts. So accelerometers were added. The reasoning is well known: an accelerometer at rest feels gravity, and gravity tells where down is. The accelerometer was therefore used as an inclinometer, in quadrotors and in the commercial attitude sensors mounted on them. The robots flew.

An accelerometer, however, measures the acceleration minus gravity, expressed in the body frame, $\bm a=\R^\top(\ddot{\p}+g\,\e)$. If we substitute the ideal model of the quadrotor, equation~\eqref{eq:p} with $\bm\Sigma=\bm 0$, gravity disappears:
\begin{equation}
\bm a=\frac{u_f}{m}\,\e .
\label{eq:acc}
\end{equation}
The two lateral components are zero whatever the inclination is. According to the model that everybody was using, the sensor that everybody was using could not say anything about the inclination. The Australian group had seen the difficulty already in 2002. Since the flyer accelerates laterally as soon as the rotor plane is inclined, they wrote, ``it is impossible to use the accelerometers to provide an estimate of the gravitational direction''~\cite{pounds02}. And yet, in the following years, the robots that did so were flying.

\begin{figure}[t]
\centering
\input{accel}
\caption{The same accelerometer in two situations. On a table its lateral component is due to the inclination. On a quadrotor in flight it is due to rotor drag, and therefore to the velocity.}
\label{fig:acc}
\end{figure}
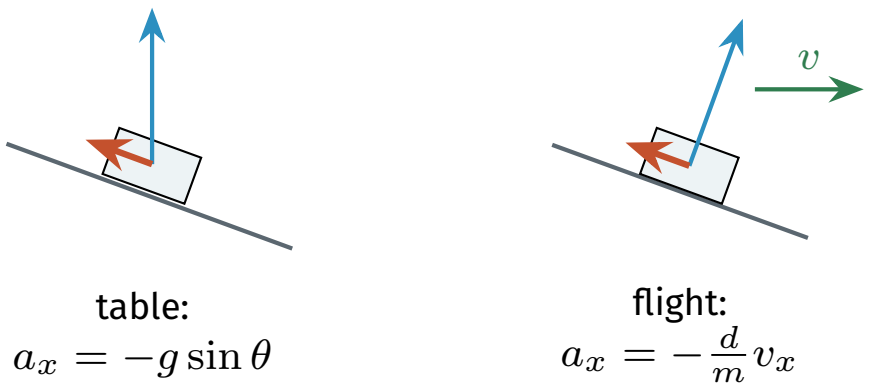

In 2010 Philippe Martin and Erwan Sala\"un explained it~\cite{martin10}. What was missing in the model was, once again, a small force. When a rotor moves through the air it feels a drag in its own plane, roughly proportional to the velocity. In the simplest form,
\begin{equation}
m\ddot{\p}=-mg\,\e+u_f\R\e-\R\bm D\R^\top\dot{\p} ,\quad \bm D=\mathrm{diag}(d,d,0),
\label{eq:drag}
\end{equation}
and the lateral components of the accelerometer become
\begin{equation}
a_x=-\frac{d}{m}\,v_x,\qquad a_y=-\frac{d}{m}\,v_y,
\end{equation}
where $v_x$ and $v_y$ are the components of the velocity in the body frame. On a quadrotor the lateral accelerometers measure the velocity, not the acceleration and not the inclination (Fig.~\ref{fig:acc}).

\begin{table}[t]
\caption{The same sensor and the same controller $\dot\theta=k(\theta_d-\theta_m)$ on three different bodies, in the plane and for small angles.}
\label{tab:acc}
\small\sffamily
\setlength{\tabcolsep}{3.2pt}
\begin{tabular}{@{}llll@{}}
\toprule
body & motion & $\theta_m$ & what the loop does\\
\midrule
not accelerating & $\dot v=0$ & $\theta$ & controls the angle\\[2pt]
ideal quadrotor & $\dot v=g\theta$ & $0$ & nothing, it is open\\[2pt]
with rotor drag & $\dot v=g\theta-\frac{d}{m}v$ & $\frac{d}{mg}\,v$ & controls the velocity,\\
 & & & and so the angle\\
\bottomrule
\end{tabular}
\end{table}

\paragraph{Why it worked anyway.} It is worth following the argument to the end, in the simplified form in which I like to present it. An attitude estimator that trusts the accelerometer computes a pseudo-angle $\theta_m=-a_x/g$. Consider the most elementary controller, which commands the angular velocity in proportion to the error, $\dot\theta=k(\theta_d-\theta_m)$, and put it on three bodies (Table~\ref{tab:acc}). On a body that does not accelerate, $\theta_m=\theta$ and the angle converges to the desired one. On the ideal quadrotor $\theta_m$ is always zero. The controller believes that it is closing a loop, the loop is open, and the robot cannot be stabilized in this way. On a quadrotor with rotor drag, $\theta_m$ is proportional to the velocity $v$, and the closed loop becomes
\begin{equation}
\dot v=g\,\theta-\frac{d}{m}\,v,\qquad \dot\theta=k\Big(\theta_d-\frac{d}{mg}\,v\Big).
\label{eq:loop}
\end{equation}
Its characteristic polynomial is $s^2+\frac{d}{m}s+\frac{kd}{m}$, so it is asymptotically stable for every $k>0$, and at the equilibrium $\theta=\theta_d$. The controller that had been designed to regulate an angle was in fact feeding back a velocity, and by stabilizing the velocity it brought the angle where it had to be. So nobody had a reason to complain. In the same years in which the community had discarded, correctly, many terms of the helicopter models, it had discarded also the one that explained why its own robots were flying.

\paragraph{Three lessons.} I have used this episode more than once to close a talk, because it teaches three things that go beyond quadrotors. The first is that solving a problem is not enough. A design based on a wrong assumption can result in a system that works, and every successful flight seems to confirm the assumption. A method that works does not necessarily help us to understand the phenomenon.

The second is that the meaning of a measurement depends on the dynamics of the body that carries the sensor. The same chip is an inclinometer on a table and a velocity sensor on a quadrotor. One should look at the nature of things and not at the label on the box, and models are our friends in this.

The third is that understanding should be the goal. For years the inconsistency was in front of everybody, and few people cared, because the problem was considered solved. A system that works is only a partial achievement of knowledge, and it would be a pity if a partial achievement were enough to extinguish our curiosity. George Box wrote that all models are wrong but some are useful~\cite{box}. The story of the accelerometer suggests a variation: all models are wrong, but some work when they are combined together, and there is another model that explains why.

The small drag had one more surprise. In 2018, with Matthias Faessler and Davide Scaramuzza, we found that the model~\eqref{eq:drag}, also with different drag coefficients along the three axes, is still differentially flat~\cite{faessler}. The drag can be put back into the model without losing the gift, and in our experiments this reduced the tracking error by about one half.

\subsection{2011: mastery, with conditions}

The agile maneuvers came quickly. Stanford studied the aerodynamic effects that appear away from hovering and used them in a stall turn~\cite{huang}. In Zurich, quadrotors learned to perform multiple flips by correcting the maneuver from one trial to the next~\cite{lupashin}. In 2011 Daniel Mellinger and Vijay Kumar flew through narrow passages at high inclination, with trajectories of minimum snap~\cite{mellinger}. Their method rests on the differential flatness of the quadrotor with position and heading as flat outputs. It is the property that Koo and Sastry had shown in 1998 for the approximate model of the helicopter~\cite{koo}, and that in the quadrotor needs no approximation (Section~\ref{sec:toy}). In the same year Mark M\"uller, Sergei Lupashin and Raffaello D'Andrea made quadrotors juggle a ball~\cite{muller11}.

From this point on I cannot tell this history only from the documents, because I was there. I had started to work on flying robots in 2010, coming from ground robots and multi-robot systems, and they soon became my main line of work. I was at those conferences, and I remember the effect of those videos on the people in the room. A machine that a few years before could barely hover was doing things that most of us had not imagined. The reader should take what follows as the account of a witness, with the advantages and the defects of witnesses.

\begin{figure}[t]
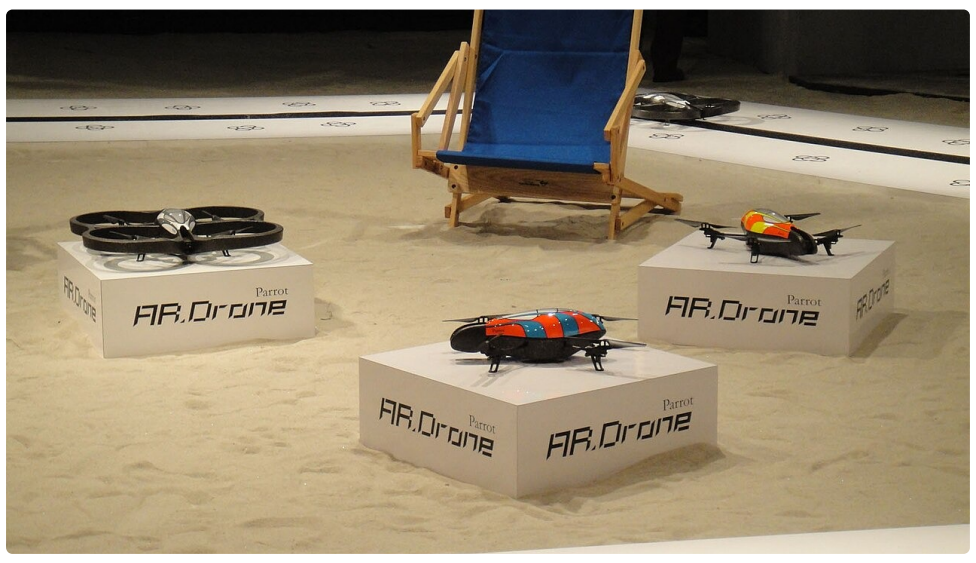

\centering
\panel{.75}{3.6cm}{ardrone}{}
\caption{The Parrot AR.Drone, one of the commercial quadrotors that made it possible to start without soldering.}
\label{fig:aero}
\end{figure}

Behind those videos there was the work of ten years, and also the work of people who had never thought of a quadrotor. The cinema had developed motion capture to give a body to its digital characters, and motion capture gave to the robots an almost perfect knowledge of where they were. It is like playing in god mode: the sensor is there, but one can forget that it is there. Any sensor on board is different, because it has its own dynamics and its own limits, and when it is in the loop the system to be controlled is no longer the same. The industry of smartphones wanted small and good sensors, and made them for everybody. The first commercial quadrotors that could be used for research appeared, from Ascending Technologies and from Parrot (Fig.~\ref{fig:aero}), and one could finally start without soldering. Robotics likes to tell its history as a history of ideas. A good part of it is a history of components that became cheap for other reasons.

So, after ten years, the control of the quadrotor was completely mastered: with an almost perfect measurement of the state, indoors and without wind, in an environment that was static, known and structured.

\section{The golden decade, 2012--2021}
\label{sec:golden}

\begin{figure}[t]
\centering
\input{pubs}
\caption{Publications per year in IEEE Xplore with at least one of the words \emph{quadrotor}, \emph{quadrocopter}, \emph{quadcopter}, \emph{multirotor}, \emph{multi-rotor} or \emph{aerial robot*}. Data extracted in June 2022.}
\label{fig:pub}
\end{figure}
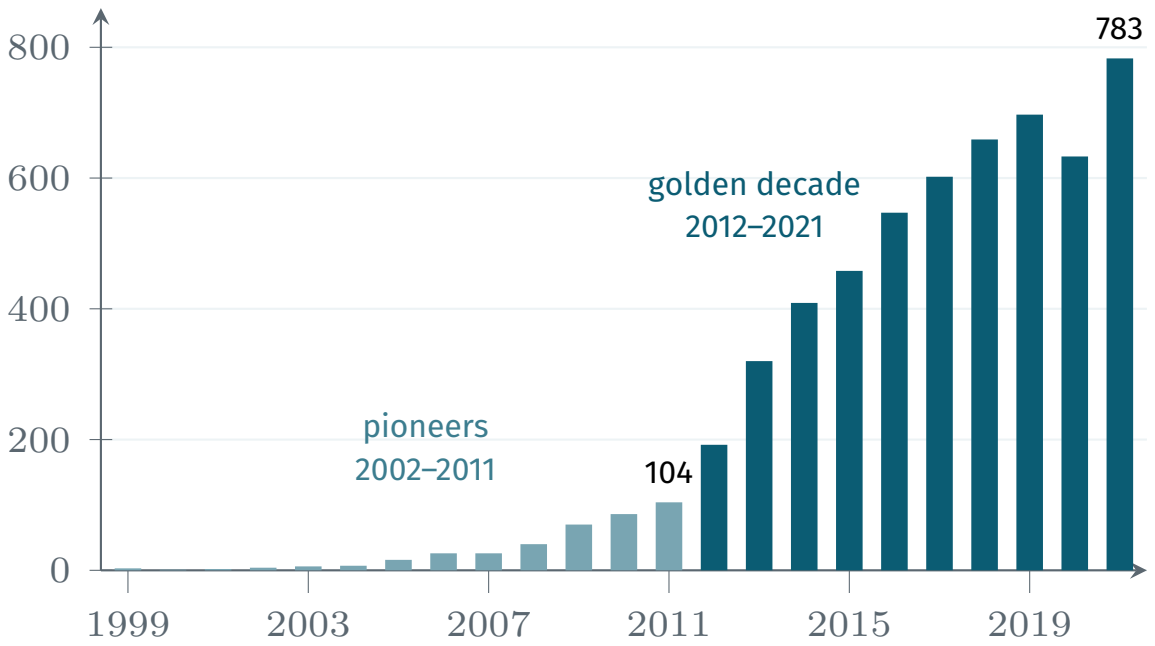

One could say that the problem was solved, and ask what was left for the following ten years. What was left was a golden decade (Fig.~\ref{fig:pub}). In 2011 IEEE Xplore contained about one hundred publications on the subject. In 2021 it contained almost eight hundred. Their authors took two different roads. Some considered the quadrotor a finished object and used it. Others opened the machine again.

\subsection{The quadrotor as a generic robot}

For the first road the quadrotor was the simplest robot that moves in three dimensions. The most important result was to leave the motion capture room. Visual and inertial measurements were fused on board and in real time~\cite{weiss}, and autonomous navigation through the floors of a building was obtained with the computer, the laser and the cameras carried by the robot~\cite{shen}. On this basis grew planning, exploration, coordination of many robots and interaction with people. This is how I entered the field as well. For me, in 2010, the quadrotor was a tool to test algorithms in three dimensions, and only later I became fascinated by the tool.

In this road control had not disappeared. Each new condition brought back a term that had been neglected. At high speed the aerodynamic forces are no longer small, and they were treated by estimating them from the measured accelerations, as in incremental nonlinear dynamic inversion~\cite{tal}, or by learning them from data inside a predictive controller~\cite{torrente}. Failures were another new condition. Mark Mueller and Raffaello D'Andrea showed that a quadrotor can keep flying after the loss of one, two or even three propellers, if one accepts that it spins~\cite{mueller14}. The controller could not restore the lost actuator. It could give up the part of the task that was no longer possible, the heading, and save the rest.

\subsection{The machine reopened}

The second road started from a limit. The quadrotor had won because its propellers are all parallel, so the lateral force is zero. But the same parallel propellers are also its weakness. To push sideways it must incline its whole body. For a robot that touches a wall, or that holds a tool still while the wind blows, this is a serious problem, and no controller can solve it, because the force that is needed is not among those that the machine can produce.

So one changes the drawing. For any arrangement of $n$ propellers the model can be written as
\begin{equation}
\begin{aligned}
m\ddot{\p}&=-mg\,\e+\R\bm F\bm u,\\
\J\dot{\w}&=-\w\times\J\w+\bm M\bm u,
\end{aligned}
\label{eq:general}
\end{equation}
where $\bm u\in\mathbb{R}^n$ collects the intensities of the thrusts, and $\bm F$ and $\bm M$ contain only geometry and aerodynamic coefficients: where the propellers are, where they point, in which direction they turn. These two matrices are the design. In the quadrotor $\bm F$ has rank one, so there is only one direction in which the robot can push. If at least six propellers point in suitably different directions, the matrix $[\bm F^\top\ \bm M^\top]^\top$ has rank six, and force and moment can be chosen independently within the limits of the motors.

Several groups arrived at this idea by different ways. Markus Ryll, Heinrich B\"ulthoff and Paolo Robuffo Giordano kept the four propellers and let them tilt actively~\cite{ryll}. Guangying Jiang and Richard Voyles used six propellers fixed in nonparallel directions, and showed that such a hexrotor resists a gust faster than a standard one, because it does not have to incline first~\cite{voyles}. Dario Brescianini and Raffaello D'Andrea arranged eight reversible propellers so that the vehicle can fly in any orientation~\cite{brescianini}, and Voliro obtained a similar freedom with six propellers that rotate around their arms~\cite{voliro}. In Tokyo, Moju Zhao and colleagues divided the robot into links, each with its own pair of rotors that can be oriented, and obtained DRAGON, a machine that changes shape while it flies~\cite{dragon}. The group of Davide Scaramuzza in Zurich gave to a quadrotor four arms that fold, to pass through narrow gaps~\cite{falanga}.

This is also the road on which I have spent most of my own work. In 2015, with Sujit Rajappa, Markus Ryll and Heinrich B\"ulthoff, we considered a hexarotor whose propellers are tilted by fixed angles, and we asked which angles are the best ones for a given task~\cite{rajappa}. A machine of this kind pays for the lateral force with some efficiency, because part of the thrusts cancel each other. So with Ryll and Davide Bicego we built FAST-Hex, a hexarotor that morphs: a single additional motor tilts all the propellers together, and the same robot can be an efficient multirotor while it travels and a fully actuated one when it has to push~\cite{fasthex16,fasthex22}. With Marco Tognon we studied how to reach any orientation with propellers that push in one direction only, for which at least seven of them are necessary~\cite{tognon18}. What these designs were meant for is the subject of Section~\ref{sec:contact}.

\begin{figure*}[t]
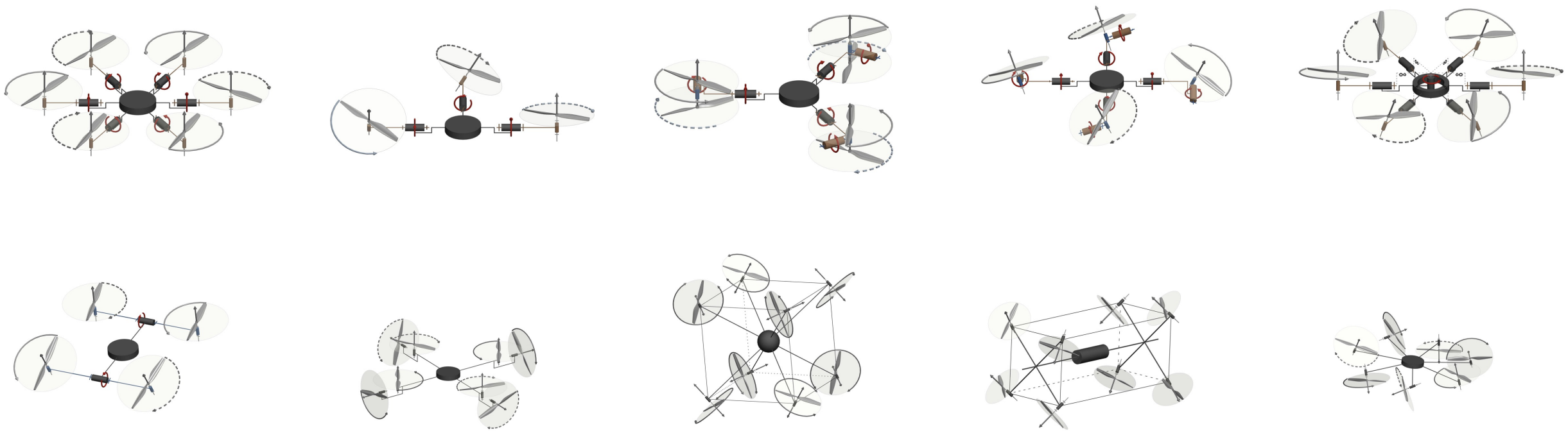

\centering
\foreach \n in {258,267,264,256,252}{\includegraphics[width=.17\linewidth,height=2.6cm,keepaspectratio]{taxonomy-\n}\hspace{.018\linewidth}}\\[2mm]
\foreach \n in {251,266,253,259,268}{\includegraphics[width=.17\linewidth,height=2.6cm,keepaspectratio]{taxonomy-\n}\hspace{.018\linewidth}}
\caption{The design reopened. Ten of the arrangements of propellers collected in the taxonomy of~\cite{hamandi}. Position, orientation and additional joints of the propellers determine the matrices $\bm F$ and $\bm M$, and therefore the forces and moments that the vehicle can produce.}
\label{fig:taxonomy}
\end{figure*}

The variety became so large that it was necessary to put it in order. Fig.~\ref{fig:taxonomy} shows some of the arrangements that we collected with Mahmoud Hamandi and other colleagues in a taxonomy based on the matrices of~\eqref{eq:general}~\cite{hamandi}.

Here is the irony of this history. In the helicopter the lateral force was the obstacle. The quadrotor eliminated it by design. And then it was put back by design, no longer as an unwanted companion of the moment but as an independent input.

\subsection{Back to the task of 1991}
\label{sec:contact}

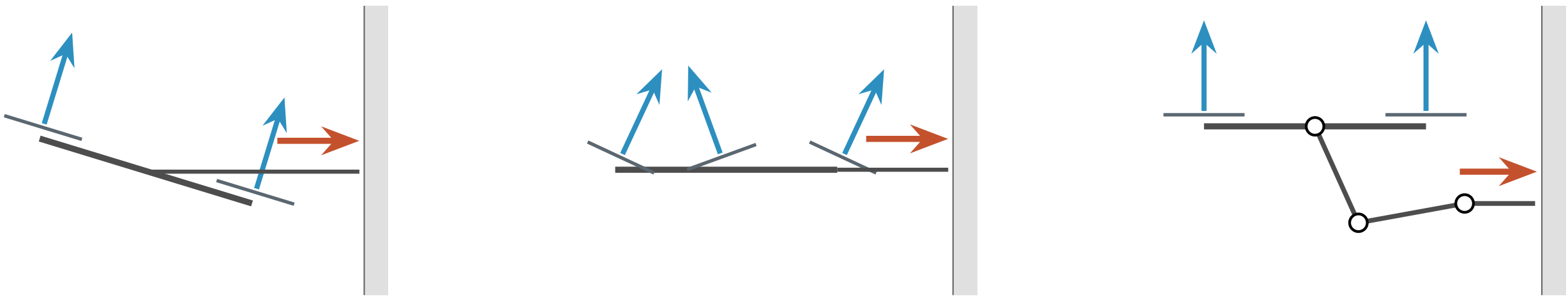
\begin{figure*}[t]
\centering
\input{contact}
\caption{Three ways to push against the world. (a)~A quadrotor can produce a horizontal force only by inclining its whole body. (b)~A platform with propellers that point in different directions pushes while it remains horizontal. (c)~An arm adds dexterity, and with it new dynamics.}
\label{fig:manip}
\end{figure*}

The independent lateral force is exactly what is needed to interact with the world, and with it aerial robots could return, on better terms, to the first task they had been given. The first steps had been made with the machines that were available. In 2010 a quadrotor with an additional actuator pushed against a wall while remaining horizontal~\cite{albers}. In 2011 Pounds, Bersak and Dollar analyzed what happens to the stability of a helicopter when it grasps an object~\cite{pounds11}, and Mellinger and colleagues equipped quadrotors with light grippers and estimated the inertia of the grasped object in flight~\cite{mellinger11b}. Then came arms, cables, several robots that carry the same load, and platforms designed for contact from the beginning (Fig.~\ref{fig:manip}).

My contribution belongs to the last group. With Ryll, Bicego and the groups of Gianluca Antonelli and Fabrizio Caccavale, we proposed to see a fully actuated multirotor as a \emph{flying end-effector}~\cite{ryll17,ryll19}. In a manipulator the end-effector is the part that touches the world, and an arm is there to bring it to the right place and to give it the right force. A multirotor with tilted propellers can do both by itself. It chooses its position and its orientation independently, and when it is in contact it controls the force and the moment that it exchanges with the environment along all the six directions, with a rigid tool and without any arm. The design had been available for some years. What this paradigm added was a reason to want it, and I like to think that it helped fully actuated platforms to become a common choice when the task is physical interaction.

The state of this field in 2022 is described in the survey that I wrote with Anibal Ollero, Marco Tognon, Alejandro Suarez and Dongjun Lee~\cite{ollero}. More than thirty years after the first competition, moving an object with a flying robot is still a subject of research.

\section{Discussion: solved, for which machine?}
\label{sec:discussion}

\subsection{What reopens a solved problem}

In the whole history, every time the question was closed something reopened it, and it was always one of two things: a new design, or a new task for the same design. The two feed each other, because a new task asks for a new machine, and a new machine makes new tasks imaginable. The toy reopened what the helicopter had closed. The onboard sensors reopened what motion capture had closed. The tilted propellers reopened what the toy had closed. ``Solved'' is a word that needs a complement: solved for this machine, for this task, under these assumptions.

\begin{figure}[t]
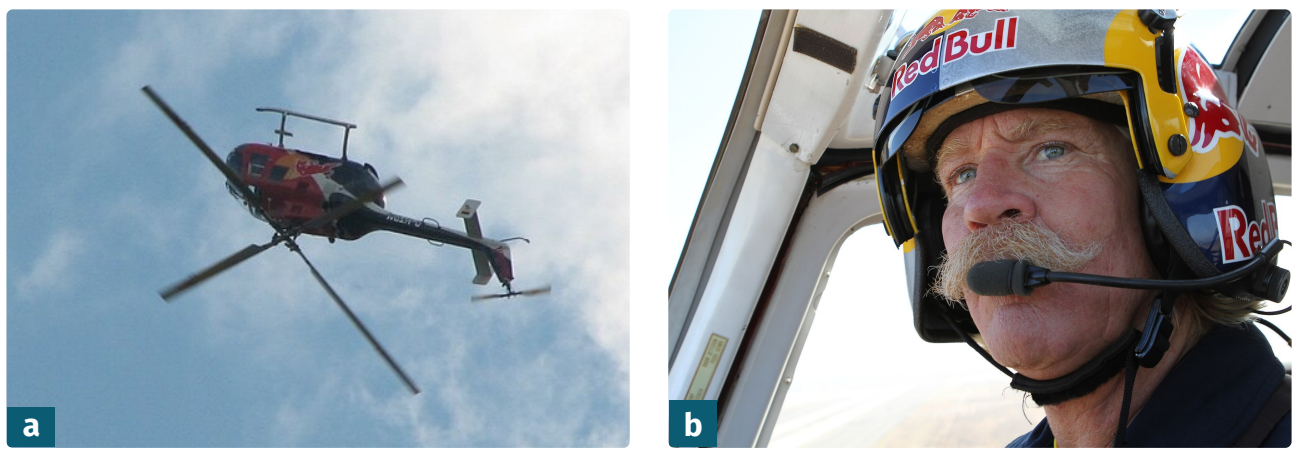

\centering
\panel{.485}{2.9cm}{helicopter-loop}{a}\hfill\panel{.485}{2.9cm}{chuck-aaron}{b}
\caption{The wish has changed. (a)~A Bo\,105 helicopter during a loop, 2008. (b)~Chuck Aaron, pilot of aerobatic helicopters, in flight, 2011.}
\label{fig:loop}
\end{figure}

The helicopter itself shows it. When Sikorsky designed it, nobody had asked it to fly upside down. Today there are pilots who do loops with a helicopter, something that was not intended at all by its first designers. What has changed most is not the principle of the machine. It is the wish (Fig.~\ref{fig:loop}).

Aerial robots offer many occasions of this kind, because of what they are made of. In most robots the electrical and the mechanical domains meet in the actuators. In a flying robot there is a third one, the aerodynamic domain, which is the hardest to model and to use, and even more so when the robot flies close to the surface that it must touch.

New hardware is arriving also now, and it comes with new equations of actuation, motion and measurement. Neuromorphic cameras and processors close the loop in a different way~\cite{vitale}. Sensors placed under the rotors measure directly thrust and velocity~\cite{davis}, and light whiskers feel a contact before it happens, or the motion of the air~\cite{deer}. Flapping wings, the oldest dream of all, ask for new models, from energy-based ones~\cite{califano} to the study of how an insect turns passively into the wind~\cite{olejnik}. New tasks are arriving too: to transport, to manipulate, to inspect, to fly very fast with precision.

\begin{figure}[t]
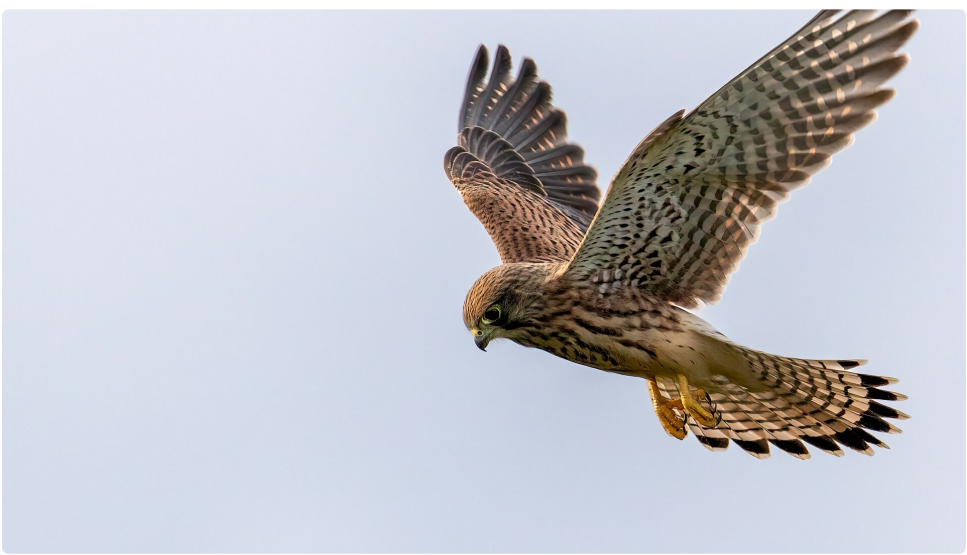

\centering
\panel{.75}{3.6cm}{kestrel}{}
\caption{An old master: a kestrel in hovering flight.}
\label{fig:next}
\end{figure}

The most challenging task, in my view, is easy to state: an aerial robot that keeps its position with an accuracy of one millimeter in any wind. Look at a bird that stays in the wind and keeps its head still, while the rest of the body moves (Fig.~\ref{fig:next}). No robot of ours can do it, and we do not fully understand how the bird does it. Hamel, who has thought about the same example, considers it achievable in twenty or thirty years, and points to the actuators: a large multirotor has a maximum thrust of about twice its weight, a small racing one about ten times, and reacts much faster~\pc{H}. It is again a problem of design and of control together.

\subsection{The question of today: what are more propellers for?}
\label{sec:redundancy}

If I had to choose the episode of this history that is happening now, I would choose redundancy. The quadrotor of the pioneers had none. It has four propellers, and it must produce one thrust and three moments, so for every request there is only one answer. The machines of the last decade often have more propellers than they strictly need, and then the same force and the same moment can be obtained with infinitely many combinations of rotor speeds. Somebody has to choose. In most cases a control allocator does it, and it takes the combination that costs least, or that keeps the motors far from their limits~\cite{johansen}. It works, and the robots fly well. Redundancy looks like a closed chapter.

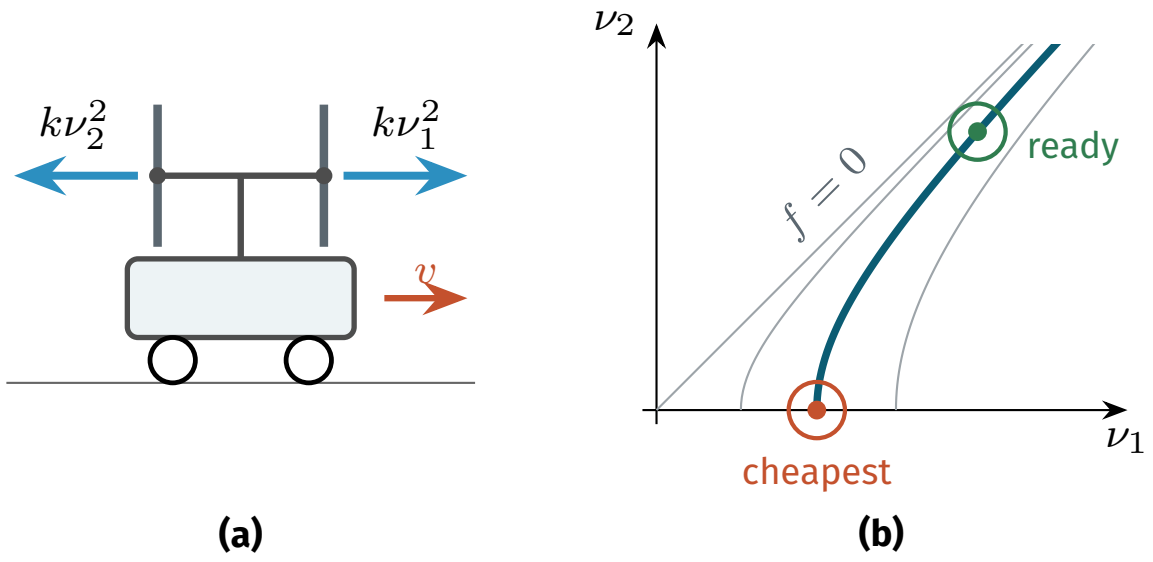
\begin{figure}[t]
\centering
\input{ready}
\caption{Same force, different readiness. (a)~A cart with two opposed propellers. (b)~Each curve collects the pairs of rotor speeds that give the same force $f$ when the cart is at rest. The cheapest point of the curve lies on the axis. Moving along the curve costs energy, and the same change of speed (the small circles) spans a wider range of forces.}
\label{fig:ready}
\end{figure}

In the plenary that I gave in Corfu in 2026 I asked whether we had really understood it. The simplest machine that raises the doubt is a cart pushed by two propellers that blow in opposite directions (Fig.~\ref{fig:ready}a), with rotor speeds $\nu_1,\nu_2\ge 0$. If the cart moves with velocity $v$ in still air, the net force is approximately
\begin{equation}
f=k\,(\nu_1^2-\nu_2^2)-c\,(\nu_1+\nu_2)\,v ,
\label{eq:cart}
\end{equation}
where $k$ and $c$ are positive coefficients of the propellers. Suppose that the cart is at rest and that no force is needed. The cheapest choice is obvious: both propellers are still. But it is also the worst moment to receive a push. The thrust grows with the square of the speed, so around zero a small change of speed produces almost no force, and the cart is, for an instant, unable to answer. If both propellers turn at the same speed $\nu$ the net force is again zero, and energy is spent for apparently nothing. Now, however, the same small change of speed gives a force proportional to $\nu$. The two states are identical for whoever looks only at the force, and they are very different for whoever is about to need another one (Fig.~\ref{fig:ready}b).

Our body has always known this. Before a push that we expect, we contract the muscles on the two sides of a joint against each other. The joint does not move, we get tired, and we are ready~\cite{hogan}. A redundant multirotor can do the same with the air, and its propellers can be seen as a flying muscle~\cite{muscle}. How much readiness can be bought in this way is decided first of all by the design. Where the propellers help each other the possible choices are bounded and there is little to gain, while where they oppose each other the margin is large~\cite{muscle,foliations}. It is not unlimited, because a motor that already fights the drag of a fast propeller has less torque left to accelerate it~\cite{daam}. Once more, the drawing of the machine writes the control problem.

The last term of~\eqref{eq:cart} should sound familiar to the reader who has arrived here. It is another small force, normally neglected. A propeller that advances along its axis meets the air at a different angle and pushes a little less, one that retreats pushes a little more, and the effect grows with the speed of rotation. When the two propellers work against each other the net thrust does not change, but the term $c\,(\nu_1+\nu_2)$ does, and the cart becomes harder to push away, although nobody is holding it~\cite{vada}. No controller reacts, and no sensor is involved. In this history a lateral force was an obstacle and became an input, and a drag was an imperfection and became a measurement. This force could follow the same path, from a disturbance to something that is regulated on purpose. For a robot that has to touch the world while the air moves around it, the way in which it yields could matter as much as the force that it commands~\cite{readiness}.

The same surprise exists on the side of the design. In 2015 we had looked for the best angles of the propellers of a hexarotor, as if there were one best answer. For regular arrangements, and if one asks for a machine that is equally capable in all directions, the best answers are not isolated. They form continuous families, along which the propellers can change orientation and the quality of the design remains the same~\cite{nfive}. There is freedom also where we thought that we had finished choosing.

I do not present these results as an arrival. They come from models and from data of propellers, and what they are worth in flight, outdoors and in contact, is still to be shown. I mention them because they have the form of the other episodes. The allocators work, as the accelerometers worked, and working well is what made us stop asking. The bird that waits in the wind is probably not in its cheapest state. It might be in its most ready one, and we do not know yet how to say this precisely.

\subsection{How design and control select each other}

Design and control shape each other also in a slower way, which resembles natural selection. Many machines are proposed, and the ones that survive are often the ones that we are able to control, to build and to repair. Pounds observes that quadrotors are neither more efficient nor more maneuverable than helicopters, as many believed, and that they won because they are simple and easy to maintain~\pc{P}. A plain controller is part of this simplicity: the large majority of the quadrotors that fly today still use some form of PID.

In this selection control has the role of a parent. It helps a newborn robot to take its first breath and its first steps, and then it becomes transparent, as when we walk without thinking that we are walking. This is perhaps why it is so easy to call it solved. A design that finds nobody able to teach it to walk is abandoned, and it may be a very good design.

The quadrotor was such a machine. If somebody had proposed in 1950 to work on it, the answer could well have been that de Bothezat had already tried, and that the helicopter existed. The discussion might have ended there. It would have been a reasonable answer, and it would have been wrong, because the motors, the sensors and the computers that were missing would one day arrive, and for other reasons.

\subsection{And if a machine learns all this by itself?}

In 2017 a neural network trained with reinforcement learning stabilized a real quadrotor that had been thrown upside down in the air~\cite{hwangbo}, and in 2023 an autonomous quadrotor controlled by a learned policy won races against human champions~\cite{kaufmann}. One could imagine that model-based control would one day be used only rarely. What would remain of this history?

I think that all of it would remain. The small force of the helicopter creates a pendulum in its zero dynamics, in the quadrotor this force is zero by design, and the lateral accelerometers of a quadrotor feel its velocity. These facts do not depend on who writes the controller, and they were true also when nobody knew them and the robots were flying anyway. Learning is a powerful tool. It can deal with effects that are too complex to model, and it could point to a controller or to a design that nobody had thought of. A learned policy could even discover by itself that it is convenient to let the propellers fight each other before a gust. But then somebody would still want to know why that controller works, and why that design is good. The accelerometer is a warning in this sense: a thing that works, and that is explained in the wrong way, is a beautiful occasion to understand something, and it can stay unnoticed for years.

\section{Conclusion}

I have told the history of the quadrotor through one small lateral force. In the helicopter it is there and it disturbs. In the works of the 1990s it is neglected, with care. In the quadrotor it is zero by design, which made exact, for a machine that had been abandoned, a model that was approximate for the machine that had won. A different small force, the drag of the rotors, was neglected by almost everybody, and it was the reason why the accelerometers worked. In the last decade the lateral force has come back on purpose, because a robot that touches the world needs it. Today many machines have more propellers than they need, and we are learning that two ways of producing the same force are not equivalent.

The people who made this history rarely worked on control alone. They designed rotors, assembled batteries, wrote software, and chose where to put the center of mass. The controller that finally flew was often simple, because much of the difficulty had been removed before, in the design. Is control a solved problem in aerial robotics? For a given machine, a given task and given assumptions, it may be. The history suggests that at least one of the three will soon change.

There is also a practical advice for those who are young and want to make a difference. Do not look only at what is mainstream. Go back and study the abandoned designs, the ones that appear in one publication and then are never heard of again. One of them may be only waiting.

\section*{Acknowledgments}
I thank Pauline Pounds, Tarek Hamel and Pedro Castillo-Garcia for their time, their memories and their material, and Saket Vora for the material on the Stanford platform. 

This work is the written companion of four keynotes, and I would not have done this research without the invitations to give them. The first was the plenary lecture at the International Conference on Unmanned Aircraft Systems (ICUAS) in Dubrovnik, on 22 June 2022, the second the keynote at the International Micro Air Vehicle Conference (IMAV) in Delft, in September 2022, the third the short keynote at ICRA@40 in Rotterdam, on 26 September 2024, and the fourth the plenary lecture at ICUAS in Corfu, on 17 June 2026, from which Section~\ref{sec:redundancy} comes. For ICUAS 2022 I thank Stjepan Bogdan and Alejandro Suarez. For IMAV 2022 I thank Guido de Croon. For ICRA@40 I thank Stefano Stramigioli and Frank Park, general chairs, and Tamim Asfour, Allison Okamura and Eiichi Yoshida, program chairs. For ICUAS 2026 I thank Anthony Tzes, Andrea Monteri\`u and Kimon Valavanis. I also thank the audiences, whose questions and requests after the keynotes convinced me to write.

\section*{Funding}
This work was partially funded by the European Commission Horizon Europe Framework under project AutoAssess (101120732).

\section*{Origin of this work and use of AI}
{\footnotesize\sffamily
This work comes from a long study that I made for the keynotes listed in the acknowledgments. For them I collected and read the literature of each period, looked for videos, pictures and documents of the early machines, and asked some of the people who built the first robotic quadrotors how it had really been. The narrative, the choice of the episodes, the ideas and the interpretations come from that study and from my own experience in the field. I used an AI tool, Claude Opus 5.6 (Anthropic), to organize the material and to draft and polish the English text and figures, and the content and the responsibility for it are mine.
\par}

\input{credits}

\section*{Personal communications}
{\small\begin{description}[leftmargin=2.1em,labelwidth=1.6em,itemsep=1pt,font=\normalfont]
\item[\pc{P}] P.~Pounds, University of Queensland, written communication to the author, 13 June 2022.
\item[\pc{C}] P.~Castillo-Garcia, CNRS, Heudiasyc, Universit\'e de Technologie de Compi\`egne, written communication to the author, 19 June 2022.
\item[\pc{H}] T.~Hamel, I3S, Universit\'e C\^ote d'Azur and CNRS, telephone conversation with the author, June 2022, from the author's notes.
\end{description}}

{\small\bibliographystyle{unsrtnat}\bibliography{references}}

\input{bio}
\end{document}

%% file: timeline.tex
\begin{tikzpicture}[x=\textwidth/100,y=1cm,font=\sffamily\scriptsize]
  \fill[pale] (0,-.16) rectangle (29,.16);
  \fill[accent!30] (29,-.16) rectangle (47,.16);
  \fill[accent!60] (47,-.16) rectangle (75,.16);
  \fill[accent] (75,-.16) rectangle (93,.16);
  \fill[warm] (93,-.16) rectangle (100,.16);
  \node at (14.5,0){before robotics};
  \node at (38,0){the 1990s};
  \node[white] at (61,0){decade of the pioneers};
  \node[white] at (84,0){golden decade};
  \node[white] at (96.5,0){today};
  \newcommand{\up}[4]{\draw[warm,semithick] (#1,.16)--(#1,#2);
  \fill[warm] (#1,.16) circle(1.3pt);
  \node[anchor=south west,align=left,inner sep=1.5pt,xshift=-2pt] at (#1,#2){{\bfseries\color{warm}#3} #4};}
  \newcommand{\dn}[4]{\draw[accent,semithick] (#1,-.16)--(#1,-#2);
  \fill[accent] (#1,-.16) circle(1.3pt);
  \node[anchor=north west,align=left,inner sep=1.5pt,xshift=-2pt] at (#1,-#2){{\bfseries\color{accent}#3} #4};}
  \up{1.5}{1.05}{1907}{Gyroplane\\of Breguet and Richet}
  \up{10}{.35}{1922}{Oehmichen,\\de Bothezat}
  \up{20}{1.05}{1942}{Sikorsky R-4}
  \up{30}{.35}{1989}{Gyrosaucer}
  \up{41}{1.05}{1999}{Roswell Flyer,\\Draganflyer}
  \up{49}{.35}{2002}{first robotic\\X4-flyers}
  \up{62}{1.05}{2006}{rotors and motors\\for direct drive}
  \up{76.5}{.35}{2012}{tilting and\\tilted propellers}
  \up{87}{1.05}{2016--19}{omnidirectional,\\morphing, end-effector}
  \dn{30}{.35}{1992}{Hauser et al.:\\small coupling}
  \dn{40}{1.1}{1998}{Koo and Sastry: approximate\\model of the helicopter is flat}
  \dn{49}{.35}{2003--07}{first hovering\\flights}
  \dn{64}{1.1}{2010}{the role of the\\accelerometer}
  \dn{71.5}{.35}{2011}{aerobatics with\\motion capture}
  \dn{82.5}{1.1}{2018}{rotor drag is still flat}
  \dn{84.5}{.35}{2017--21}{learning\\from data}
  \dn{94}{.35}{2026}{\\readiness}
\end{tikzpicture}

%% file: families.tex
\begin{tikzpicture}[>=Stealth,font=\sffamily\scriptsize,line cap=round,line join=round]
  \tikzset{b/.style={draw=black!70,line width=.9pt,fill=pale},th/.style={->,sky,line width=1.2pt},bad/.style={->,warm,line width=1.2pt}}
  \begin{scope}
    \draw[b] (-.2,-.75)--(-.24,.55) to[out=90,in=180] (0,.95) to[out=0,in=90] (.24,.55)--(.2,-.75)--cycle;
    \draw[b] (-.22,.3)--(-.95,-.05)--(-.95,-.5)--(-.21,-.4)--cycle;
    \draw[b] (.22,.3)--(.95,-.05)--(.95,-.5)--(.21,-.4)--cycle;
    \draw[b] (-.62,-.54)--(-.72,-.82)--(-.3,-.76)--(-.25,-.48)--cycle;
    \draw[b] (.62,-.54)--(.52,-.82)--(.24,-.76)--(.25,-.48)--cycle;
    \draw[muted,line width=1.6pt] (-.75,1.02)--(.75,1.02);
    \draw[b] (0,1.02) circle(.05);
    \draw[th] (0,1.1)--(0,1.6);
    \node at (0,-1.25){(a) tail-sitter};
  \end{scope}
  \begin{scope}[xshift=2.75cm]
    \draw[b] (0,.45) ellipse (1.0 and .55);
    \draw[b] (-.95,.6)--(-1.25,.95)--(-1.2,.45)--(-1.25,-.05)--(-.95,.3)--cycle;
    \draw[b] (-.3,-.32) rectangle (.35,-.1);
    \draw[muted,line width=1.4pt] (.55,-.42)--(.55,0);
    \draw[black!70] (.35,-.21)--(.55,-.21);
    \draw[bad] (1.55,.45)--(1.1,.45) node[pos=0,above=1pt,text=warm]{wind};
    \node at (0,-1.25){(b) blimp};
  \end{scope}
  \begin{scope}[xshift=5.95cm]
    \draw[b] (.75,.05) to[out=90,in=0] (.2,.55)--(-.35,.5)--(-1.35,.3)--(-1.35,.17)--(-.35,-.05) to[out=-60,in=180] (.1,-.35) to[out=0,in=-90] (.75,.05)--cycle;
    \draw[muted,line width=1.6pt] (-1.1,.85)--(1.15,.85);
    \draw[black!70,line width=1pt] (.02,.55)--(.02,.85);
    \draw[muted,line width=1.2pt] (-1.35,-.08)--(-1.35,.55);
    \draw[black!70,line width=.9pt] (-.45,-.6)--(.65,-.6) (-.15,-.3)--(-.2,-.6) (.35,-.3)--(.4,-.6);
    \draw[th] (.02,.92)--(.02,1.6);
    \node at (0,-1.25){(c) helicopter};
  \end{scope}
\end{tikzpicture}

%% file: coupling.tex
\begin{tikzpicture}[>=Stealth,thick,font=\sffamily\small]
  \tikzset{th/.style={->,sky,line width=1.8pt},bad/.style={->,warm,line width=1.8pt},good/.style={->,leaf,line width=1.4pt}}
  \begin{scope}
    \draw[muted,line width=1.2pt] (-1.4,1)--(1.4,1);
    \draw[muted] (0,-.65)--(0,1);
    \fill (0,0) circle(2.6pt);
    \draw[thin] (0,-.6) circle(2.2pt);
    \draw[th] (0,1)--(0.55,2.5);
    \draw[bad] (0,0)--(1.1,0);
    \draw[good] (-.36,.42) arc(130:-25:.55);
    \draw[<->,muted,thin] (-.85,0)--(-.85,1) node[midway,left]{$h$};
    \node[align=center] at (0,-1.25){\textbf{(a) helicopter}\\forward force, $\ddot\theta=-\frac{mgh}{J}\theta$};
  \end{scope}
  \begin{scope}[xshift=5.9cm]
    \draw[muted] (0,1.75)--(0,0.1);
    \draw[muted,line width=1.2pt] (-.4,0.1)--(.4,0.1);
    \fill (0,1.1) circle(2.6pt);
    \draw[thin] (0,1.7) circle(2.2pt);
    \draw[th] (0,0.1)--(-.55,1.75);
    \draw[bad] (0,1.1)--(-1.25,1.1);
    \draw[good] (-.36,1.5) arc(130:-25:.55);
    \draw[<->,muted,thin] (.95,0.1)--(.95,1.1) node[midway,right]{$h$};
    \node[align=center] at (0,-1.25){\textbf{(b) tail-sitter}\\backward force, $\ddot\theta=+\frac{mgh}{J}\theta$};
  \end{scope}
  \begin{scope}[xshift=11.8cm]
    \draw[muted,line width=1.2pt] (-1.4,.6)--(1.4,.6);
    \draw[muted] (-1.85,.72)--(-.95,.72) (.95,.72)--(1.85,.72);
    \fill (0,.6) circle(2.6pt);
    \draw[th] (-1.4,.74)--(-1.4,2.5);
    \draw[th] (1.4,.74)--(1.4,1.6);
    \draw[good] (-.36,1.02) arc(130:-25:.55);
    \node[align=center] at (0,-1.25){\textbf{(c) quadrotor}\\no lateral force, no zero dynamics};
  \end{scope}
\end{tikzpicture}

%% file: shape.tex
\begin{tikzpicture}[>=Stealth,font=\sffamily\scriptsize,scale=.72]
  \tikzset{th/.style={->,sky,line width=1.3pt},rot/.style={muted,line width=1pt},arm/.style={line width=1.6pt,black!70}}
  \begin{scope}
    \draw[arm] (-1.7,0)--(1.7,0);
    \foreach \x in {-1.7,1.7}{\draw[arm] (\x,0)--(\x,.35);
    \draw[rot] (\x-.62,.38)--(\x+.62,.38);
    \draw[th] (\x,.42)--(\x,1.35);}
    \draw[fill=pale] (-.45,-.95) rectangle (.45,-.1);
    \fill (0,-.62) circle(2.2pt);
    \draw[<->,thin] (.75,-.62)--(.75,.38) node[midway,right]{$h$};
    \node[align=center] at (0,-1.75){\textbf{(a) rotors above}\\two complex eigenvalues:\\an oscillation that grows};
  \end{scope}
  \begin{scope}[xshift=5.5cm]
    \draw[arm] (-1.7,0)--(1.7,0);
    \foreach \x in {-1.7,1.7}{\draw[arm] (\x,0)--(\x,-.35);
    \draw[rot] (\x-.62,-.38)--(\x+.62,-.38);
    \draw[th] (\x,.1)--(\x,1.05);}
    \draw[fill=pale] (-.45,-.78) rectangle (.45,.1);
    \fill (0,-.38) circle(2.2pt);
    \draw[thin,dashed] (-1.05,-.38)--(1.05,-.38);
    \node[align=center] at (0,-1.75){\textbf{(b) rotors below the arms}\\one real unstable eigenvalue:\\a simple divergence};
  \end{scope}
\end{tikzpicture}

%% file: accel.tex
\begin{tikzpicture}[>=Stealth,font=\sffamily\footnotesize,scale=.9]
  \begin{scope}
    \draw[muted,thick] (1.1,-.42)--(-1.0,.35);
    \begin{scope}[rotate=-20]
      \draw[fill=pale] (-.32,.02) rectangle (.32,.38);
    \end{scope}
    \draw[->,sky,thick] (.07,.2)--(.07,1.35);
    \draw[->,warm,very thick] (.07,.2)--(-.42,.38);
    \node[align=center] at (0,-1.05){table:\\$a_x=-g\sin\theta$};
  \end{scope}
  \begin{scope}[xshift=3.95cm]
    \begin{scope}[rotate=-20]
      \draw[muted,thick] (-1,0)--(1,0);
      \draw[fill=pale] (-.32,.02) rectangle (.32,.38);
      \draw[->,sky,thick] (0,.2)--(0,1.35);
      \draw[->,warm,very thick] (0,.2)--(-.5,.2);
    \end{scope}
    \draw[->,leaf,thick] (.55,.75)--(1.35,.75) node[midway,above]{$v$};
    \node[align=center] at (0,-1.05){flight:\\$a_x=-\frac{d}{m}v_x$};
  \end{scope}
\end{tikzpicture}

%% file: pubs.tex
\begin{tikzpicture}
  \begin{axis}[width=\linewidth,height=5.3cm,ymin=0,ymax=860,xmin=1998.4,xmax=2021.6,axis lines=left,axis line style={muted},ymajorgrids,grid style={pale},
    tick label style={font=\sffamily\scriptsize,color=muted},x tick label style={/pgf/number format/1000 sep=},xtick={1999,2003,2007,2011,2015,2019},ytick={0,200,400,600,800},tick style={muted},ybar,bar width=5pt,clip=false]
    \addplot[fill=accent!55,draw=none,bar shift=0pt] coordinates{(1999,3)(2000,1)(2001,2)(2002,4)(2003,6)(2004,7)(2005,16)(2006,26)(2007,26)(2008,40)(2009,70)(2010,86)(2011,104)};
    \addplot[fill=accent,draw=none,bar shift=0pt] coordinates{(2012,192)(2013,320)(2014,409)(2015,458)(2016,547)(2017,602)(2018,659)(2019,697)(2020,633)(2021,783)};
    \node[font=\sffamily\scriptsize,accent!80,align=center] at (axis cs:2005.6,190){pioneers\\2002--2011};
    \node[font=\sffamily\scriptsize,accent,align=center] at (axis cs:2012.9,560){golden decade\\2012--2021};
    \node[font=\sffamily\scriptsize,anchor=south] at (axis cs:2011,104){104};
    \node[font=\sffamily\scriptsize,anchor=south] at (axis cs:2021,783){783};
  \end{axis}\end{tikzpicture}

%% file: contact.tex
\begin{tikzpicture}[>=Stealth,font=\sffamily\small]
  \tikzset{th/.style={->,sky,line width=1.5pt},push/.style={->,warm,line width=1.8pt},body/.style={line width=1.8pt,black!70},rot/.style={muted,line width=1pt}}
  \newcommand{\wall}{\fill[black!12] (2.35,-1) rectangle (2.6,2);
  \draw[black!60] (2.35,-1)--(2.35,2);}
  \begin{scope}
    \wall\begin{scope}[rotate=-17]
      \draw[body] (-1.15,.3)--(1.15,.3);
      \foreach \x in {-1.15,1.15}{\draw[rot] (\x-.42,.42)--(\x+.42,.42);
      \draw[th] (\x,.46)--(\x,1.45);}\end{scope}
    \draw[body,line width=1.2pt] (.08,.28)--(2.3,.28);
    \draw[push] (1.45,.6)--(2.3,.6);
    \node[align=center] at (.6,-1.55){\textbf{(a) quadrotor}\\it must incline in order to push};
  \end{scope}
  \begin{scope}[xshift=6.1cm]
    \wall\draw[body] (-1.15,.3)--(1.15,.3);
    \foreach \x/\a in {-1.15/-25,0/20,1.15/-25}{\begin{scope}[shift={(\x,.3)},rotate=\a]
      \draw[rot] (-.38,.14)--(.38,.14);
      \draw[th] (0,.18)--(0,1.15);
    \end{scope}}
    \draw[body,line width=1.2pt] (1.15,.3)--(2.3,.3);
    \draw[push] (1.45,.62)--(2.3,.62);
    \node[align=center] at (.6,-1.55){\textbf{(b) fully actuated}\\it pushes and remains horizontal};
  \end{scope}
  \begin{scope}[xshift=12.2cm]
    \wall\draw[body] (-1.15,.75)--(1.15,.75);
    \foreach \x in {-1.15,1.15}{\draw[rot] (\x-.42,.87)--(\x+.42,.87);
    \draw[th] (\x,.91)--(\x,1.85);}
    \draw[body,line width=1.4pt] (0,.75)--(.45,-.25)--(1.55,-.05)--(2.28,-.05);
    \foreach \q in {(0,.75),(.45,-.25),(1.55,-.05)}\draw[fill=white,thick] \q circle(2.6pt);
    \draw[push] (1.5,.28)--(2.3,.28);
    \node[align=center] at (.6,-1.55){\textbf{(c) with an arm}\\new joints, and a moving center of mass};
  \end{scope}
\end{tikzpicture}

%% file: ready.tex
\begin{tikzpicture}[>=Stealth,font=\sffamily\footnotesize]
  \begin{scope}[shift={(0,.75)}]
    \draw[black!60] (-1.55,-.62)--(1.55,-.62);
    \fill[pale,draw=black!70,line width=1pt,rounded corners=2pt] (-.75,-.32) rectangle (.75,.2);
    \foreach \x in {-.45,.45}\draw[fill=white,line width=.9pt] (\x,-.47) circle(.15);
    \draw[line width=1.2pt,black!70] (0,.2)--(0,.75) (-.55,.75)--(.55,.75);
    \foreach \x in {-.55,.55}{\draw[muted,line width=1.6pt] (\x,.28)--(\x,1.22);
    \fill[black!70] (\x,.75) circle(1.6pt);}
    \draw[->,sky,line width=1.5pt] (-.68,.75)--(-1.5,.75);
    \draw[->,sky,line width=1.5pt] (.68,.75)--(1.5,.75);
    \node[above] at (-1.1,.8){$k\nu_2^2$};
    \node[above] at (1.1,.8){$k\nu_1^2$};
    \draw[->,warm,line width=1.2pt] (.95,-.06)--(1.5,-.06) node[midway,above=-1pt]{$v$};
    \node at (0,-1.62){\textbf{(a)}};
  \end{scope}
  \begin{scope}[shift={(2.75,-.05)},scale=.93]
    \draw[->] (-.1,0)--(3.35,0) node[below]{$\nu_1$};
    \draw[->] (0,-.1)--(0,2.75) node[left]{$\nu_2$};
    \begin{scope}
      \clip (0,0) rectangle (3.2,2.6);
      \draw[muted!60] (0,0)--(2.7,2.7);
      \foreach \w in {.36,2.9}\draw[muted!60] plot[domain=0:2.7,samples=60] ({sqrt(\w+\x*\x)},\x);
      \draw[accent,line width=1.4pt] plot[domain=0:2.7,samples=60] ({sqrt(1.3+\x*\x)},\x);
    \end{scope}
    \draw[warm,line width=.8pt] (1.14,0) circle(.2);
    \fill[warm] (1.14,0) circle(1.9pt);
    \draw[leaf,line width=.8pt] (2.283,1.98) circle(.2);
    \fill[leaf] (2.283,1.98) circle(1.9pt);
    \node[warm,anchor=north] at (1.14,-.2){cheapest};
    \node[leaf,anchor=west] at (2.5,1.86){ready};
    \node[muted,anchor=south east,rotate=45] at (1.75,1.72){$f=0$};
    \node at (1.6,-.88){\textbf{(b)}};
  \end{scope}
\end{tikzpicture}

%% file: credits.tex
\providecommand{\ccby}[1]{\href{https://creativecommons.org/licenses/by/#1/}{CC BY #1}}
\providecommand{\ccsa}[1]{\href{https://creativecommons.org/licenses/by-sa/#1/}{CC BY-SA #1}}
\section*{Picture credits}
{\footnotesize\sffamily\raggedright
\textbf{Fig.~\ref{fig:wings}} (a)~Watanabe Seitei, Metropolitan Museum of Art, public domain; (b)~Anthony van Dyck, public domain; (c)~Leonardo da Vinci, public domain; (d)~Library of Congress, public domain; (e)~John T. Daniels, public domain; (f)~U.S. Air Force, public domain.
\textbf{Fig.~\ref{fig:early}} (a)~PHGCOM, \ccsa{3.0}; (b)~Cornu family, public domain; (c)~author unknown, 1924, public domain; (d)~US Patent 1,749,471, and National Park Service, public domain; (e)~U.S. Army Air Forces, public domain.
\textbf{Fig.~\ref{fig:toys}} Taw, \ccsa{3.0}.
\textbf{Fig.~\ref{fig:aero}} popculturegeek.com, \ccby{2.0}.
\textbf{Fig.~\ref{fig:taxonomy}} from~\cite{hamandi}, \ccby{4.0}.
\textbf{Fig.~\ref{fig:loop}} (a)~Marek Cel, public domain; (b)~U.S. Marine Corps, public domain.
\textbf{Fig.~\ref{fig:next}} Alexis Lours, \ccby{2.0}.
\textbf{Portrait of the author:} Congresso Brasileiro de Autom\'atica (CBA), Fortaleza, October 2022.
The other photographs come from Wikimedia Commons, and some are cropped. The cropped pictures under a CC BY-SA license remain under the same license. The other drawings were made for this work.
\par}

%% file: bio.tex
\section*{About the author}
{\hangindent=0.385\columnwidth\hangafter=-10
\noindent\hskip-\hangindent\smash{\rlap{\raisebox{\dimexpr\ht\strutbox-\height}{\includegraphics[width=0.35\columnwidth]{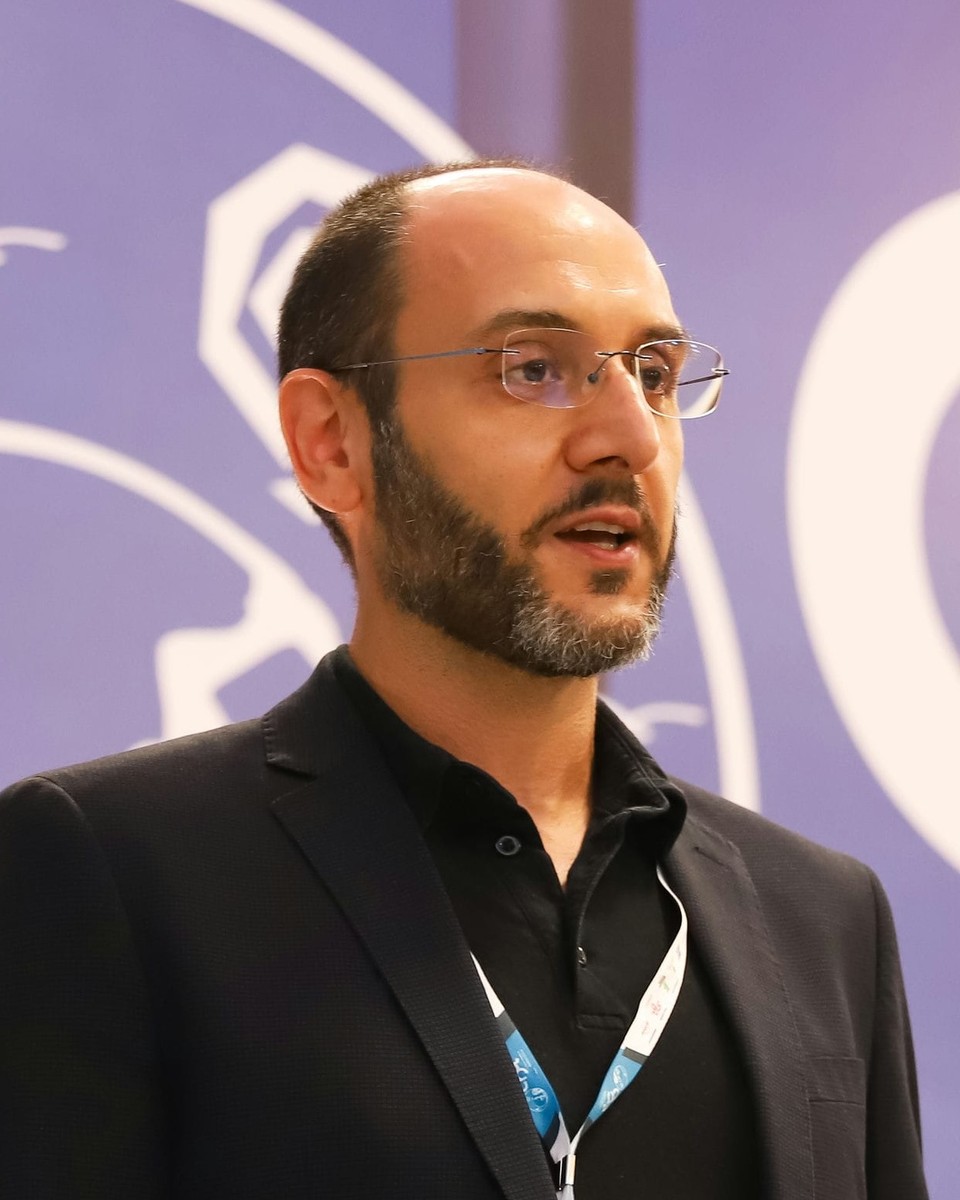}}}}\hskip\hangindent
\textbf{Antonio Franchi} is a scholar in the modeling and control of systems. He is a Fellow of the IEEE. Currently he holds Full Professorships at Sapienza University of Rome, Italy, and at the University of Twente, The Netherlands, where he holds the chair in Aerial Robotic Control. He received the PhD in System Engineering from Sapienza University of Rome in 2010. He then worked at the Max Planck Institute for Biological Cybernetics in T\"ubingen, Germany, and from 2014 to 2019 he was a permanent CNRS researcher at LAAS-CNRS in Toulouse, France, where he led the activities in aerial robotics. His research is on the modeling, design and control of aerial robots, especially those that interact physically with their environment, and on multi-robot systems. He has worked on flying robots since 2010, and in this work he tells the history that he studied and the part of it that he lived.\par}